\documentclass[10pt,british]{article}
\usepackage{lmodern}
\usepackage[T1]{fontenc}
\usepackage[utf8]{inputenc}
\usepackage{mathrsfs}
\usepackage{amsmath}
\usepackage{amsthm}
\usepackage{amssymb}
\usepackage{stmaryrd}
\usepackage{graphicx}
\usepackage[a4paper]{geometry}
\usepackage[authoryear,round]{natbib}

\makeatletter

\numberwithin{equation}{section}
\numberwithin{figure}{section}

\usepackage{microtype}
\usepackage{xcolor}
\definecolor{wongblue}{RGB}{0,114,178}
\definecolor{wongred}{RGB}{213,94,0}
\usepackage[colorlinks,citecolor=wongblue,linkcolor=wongred]{hyperref}
\newcommand{\doi}[1]{doi: \href{https://doi.org/#1}{\nolinkurl{#1}}}
\makeatother

\theoremstyle{plain}
\newtheorem{thm}{\protect\theoremname}[section]
\newtheorem{lem}[thm]{\protect\lemmaname}
\theoremstyle{definition}
\newtheorem{defn}[thm]{\protect\definitionname}
\theoremstyle{plain}
\newtheorem{prop}[thm]{\protect\propositionname}
\theoremstyle{remark}
\newtheorem{rem}[thm]{\protect\remarkname}
\theoremstyle{plain}
\newtheorem{cor}[thm]{\protect\corollaryname}
\usepackage{babel}
\providecommand{\corollaryname}{Corollary}
\providecommand{\definitionname}{Definition}
\providecommand{\lemmaname}{Lemma}
\providecommand{\propositionname}{Proposition}
\providecommand{\remarkname}{Remark}
\providecommand{\theoremname}{Theorem}

\begin{document}
\title{Efficiency bounds for the coalescing, lagged, unbiased Markov chain
Monte Carlo estimator under contractivity}
\author{Tamás P. Papp\thanks{Department of Statistics and Data Science, National University of
Singapore, Singapore. Email: t.papp@nus.edu.sg}\and{}Sam Power\thanks{School of Mathematics, University of Bristol, UK. Email: sam.power@bristol.ac.uk}}
\date{4 December 2026}
\maketitle
\begin{abstract}
The bias of Markov chain Monte Carlo (MCMC) algorithms complicates
downstream statistical inference and hinders efficient parallelisation.
Recent work by Jacob, O'Leary, and Atchadé constructs unbiased estimators
based on a lagged coupling of MCMC algorithms and promises to resolve
these issues; however, a precise theoretical understanding of the
efficiency of such estimators is lacking. We provide sharp, quantitative,
non-asymptotic bounds on the performance of these unbiased MCMC estimators.
Our central working assumption is the contractivity of the coupling
construction. We illustrate our theoretical results with several stylised
examples, including practical algorithms. Our analysis shows that
unbiased MCMC can be, and often is, as efficient as standard MCMC
while additionally being unbiased.
\end{abstract}

\section{Introduction}\label{sec:intro}

The computation of high-dimensional integrals is a foundational problem
in computational mathematics, with applications across statistics,
operations research, natural sciences, and far beyond \citep{robert2004monte}.
A well-established approach to this task is through the Monte Carlo
method, whereby the integral is represented as an expectation with
respect to a well-chosen probability measure $\pi$, and then approximated
by means of simulation. The practical efficiency of such methods is
characterised by the difficulty of generating the required samples
and the variance of the expectand under this sampling scheme.

For a wide range of sampling tasks of interest, samples from $\pi$
cannot be generated exactly, but are rather generated iteratively
by \emph{Markov chain Monte Carlo} (MCMC) methods \citep{brooks2011handbook,craiu2026handbook}:
one begins with an initial distribution $\mu$, samples $X_{0}\sim\mu$,
prescribes a Markov kernel $P$ which admits $\pi$ as a unique invariant
measure, and then gradually mutates this sample according to $X_{t}\sim P\left(X_{t-1},\cdot\right)$
until it approaches its equilibrium state. By averaging along the
trajectory of this Markov chain, one can form estimates of expectations
under $\pi$ which are consistent and asymptotically normally-distributed.
A key challenge in designing such methods is to ensure that these
asymptotic guarantees are not just window-dressing: that for finite
trajectories, these estimators have small bias and small variance.

An innovation which has garnered attention in the past decade has
been to make more elaborate use of the structure of the kernel $P$
in order to more directly attack the bias of MCMC estimators. In particular,
suppose that for arbitrary initial states $\left(x,y\right)$, one
can \emph{couple} draws $\left(X,Y\right)$ from $\left(P\left(x,\cdot\right),P\left(y,\cdot\right)\right)$
so that, on average, $\left(X,Y\right)$ are spatially closer together
than $\left(x,y\right)$ were. By judicious use of this coupling mechanism,
work of Jacob, O'Leary, and Atchadé \citep{jacob2020unbiased} demonstrates
that it is possible to construct MCMC-like estimators which are \emph{completely
unbiased} for their equilibrium values, while also being computable
in a random finite time. The proposed methodology is appealing in
that it resolves the general discomfort about the initialisation bias
which is suffered by conventional MCMC estimators, and it is straightforward
to parallelise.

While this ability to remove the initialisation bias is indeed a technical
success, from the practical side, it only tells part of the story.
Operationally, what matters to users is the computational effort which
is required in order to compute an estimator with acceptably small
error (as measured in e.g. a root-mean-square sense). To complete
the story, it is therefore imperative to develop an understanding
of both the run-time and the variance of these novel procedures.

The present work resolves these questions with sharp non-asymptotic
performance bounds under natural contractivity assumptions on the
coupling construction. Since the task of unbiased estimation is more
stringent than what is usually considered by MCMC procedures, we should
expect the approach of \citet{jacob2020unbiased} to often be more
expensive than `standard' MCMC. Bearing this in mind, one is driven
to ask whether the proposed methodology can truly succeed in generating
estimators with similar cost and variability to `standard' MCMC but
without the spectre of bias haunting them. Anticipating our results,
our analysis answers this question in the affirmative.

The outline of the paper is as follows. In Section \ref{sec:theory}
we introduce our standing assumptions, recall theoretical guarantees
about the non-asymptotic and asymptotic performance of MCMC estimators;
we then develop novel theoretical guarantees for the non-asymptotic
performance of the generalised version \citep{atchade2026unbiased}
of the unbiased estimators of \citet{jacob2020unbiased}. In Section
\ref{sec:theory-discussion} we discuss the implications of these
results and the roles of different assumptions in their proofs. In
Section \ref{sec:examples} we study the theoretical guarantees in
the context of illustrative examples, focusing on computing the theoretical
properties and clarifying the overhead of the unbiased estimators
compared to standard MCMC.

\section{Theory}\label{sec:theory}

\subsection{Notation and Definitions}\label{subsec:notation}

Throughout, our target probability distributions and Markov chains
will live on a metric space $\left(\mathcal{X},\mathsf{d}\right)$.
Given a function $f:\mathcal{X}\to\mathbf{R}$, define the Lipschitz
seminorm of $f$ by
\[
\left\Vert f\right\Vert _{\mathrm{Lip}}=\sup\left\{ \frac{\left|f\left(x\right)-f\left(y\right)\right|}{\mathsf{d}\left(x,y\right)}:x,y\in\mathcal{X},x\neq y\right\} .
\]
Write then $\mathcal{L}=\mathcal{L}\left(\mathcal{X},\mathsf{d}\right)$
for the space of Lipschitz functions on $\left(\mathcal{X},\mathsf{d}\right)$,
i.e. the set of $f$ for which $\left\Vert f\right\Vert _{\mathrm{Lip}}$
is finite.

We will consistently write $\pi_{0}$ for the probability measure
from which the initial sample is drawn, $\pi$ for the target distribution
from which we seek to sample, and $P$ for a $\pi$-invariant Markov
kernel. Given a suitable function $f:\mathcal{X}\to\mathbf{R}$, write
$Pf$ for the function $x\mapsto\int P\left(x,\mathrm{d}y\right)\cdot f\left(y\right)$. 

We will require also some notions from the theory of optimal transport.
Given two probability measures $\alpha,\beta\in\mathcal{P}\left(\mathcal{X}\right)$,
write $\Gamma\left(\alpha,\beta\right)\subseteq\mathcal{P}\left(\mathcal{X}\times\mathcal{X}\right)$
for the set of couplings of $\left(\alpha,\beta\right)$. For $p\geq1$,
define then the order-$p$ transport distance $\mathcal{T}_{\mathsf{d},p}$
between $\alpha$ and $\beta$ by
\[
\mathcal{T}^{p}_{\mathsf{d},p}\left(\alpha,\beta\right)=\inf\left\{ \mathbf{E}_{\gamma}\left[\mathsf{d}\left(X,Y\right)^{p}\right]:\gamma\in\Gamma\left(\alpha,\beta\right)\right\} .
\]
When the underlying metric $\mathsf{d}$ is clear from context, we
abbreviate $\ensuremath{\mathcal{T}_{\mathsf{d},p}}$ as $\ensuremath{\mathcal{T}_{p}}$.
We will then write that $P$ has order-$p$ contractivity constant
of at least $\kappa_{p}\in\left[0,1\right]$ if
\[
\forall x,y\in\mathcal{X},\qquad\mathcal{T}_{\mathsf{d},p}\left(P\left(x,\cdot\right),P\left(y,\cdot\right)\right)\leq\left(1-\kappa_{p}\right)\cdot\mathsf{d}\left(x,y\right),
\]
abbreviating this as `$P\in\mathcal{K}_{\mathsf{d},p}\left(\kappa_{p}\right)$'
for brevity. Note that by Jensen's inequality, $p\mapsto\kappa_{p}$
can be taken non-increasing for $p\geq1$, and that larger values
of $\kappa$ broadly correspond to Markov kernels with better mixing
properties. 

We recall the following useful equivalence:
\begin{lem}
\label{lem:contractivity-by-lipschitz-fns}Given a Markov kernel $P$
on $\left(\mathcal{X},\mathsf{d}\right)$ and a constant $\kappa_{1}\in\left[0,1\right]$,
the following are equivalent:
\begin{enumerate}
\item $P\in\mathcal{K}_{\mathsf{d},1}\left(\kappa_{1}\right)$.
\item For all $f\in\mathcal{L}$, there holds the bound $\left\Vert Pf\right\Vert _{\mathrm{Lip}}\leq\left(1-\kappa_{1}\right)\cdot\left\Vert f\right\Vert _{\mathrm{Lip}}$.
\end{enumerate}
\end{lem}

\begin{proof}
Apply Kantorovich duality. See e.g. Proposition 29 of \citet{ollivier2009ricci}
for details.
\end{proof}

Given probability measures $\alpha,\beta$ such that $\alpha\ll\beta$,
write $\chi^{2}\left(\alpha,\beta\right)$ for the chi-squared divergence
between them, defined as
\[
\chi^{2}\left(\alpha,\beta\right)=\int\beta\left(\mathrm{d}x\right)\cdot\left(\frac{\mathrm{d}\alpha}{\mathrm{d}\beta}\left(x\right)-1\right)^{2}.
\]
We now recall another useful equivalence, which will motivate an additional
definition.
\begin{lem}
\label{lem:transport-chi-squared-equiv}Given a probability measure
$\mu\in\mathcal{P}\left(\mathcal{X}\right)$ and a constant $V\geq0$,
the following are equivalent:
\begin{enumerate}
\item For all $\nu\in\mathcal{P}\left(\mathcal{X}\right)$, there holds
the bound $\mathcal{T}_{1}\left(\nu,\mu\right)^{2}\leq V\cdot\chi^{2}\left(\nu,\mu\right).$
\item For all $f\in\mathcal{L}$, there holds the bound $\mathbf{Var}_{\mu}\left[f\left(X\right)\right]\leq V\cdot\left\Vert f\right\Vert ^{2}_{\mathrm{Lip}}$. 
\end{enumerate}
\end{lem}

\begin{proof}
Assuming (1), fix bounded, Lipschitz functions $f$, $g$, and consider
$\mathbf{Cov}\left[f\left(X\right),g\left(X\right)\right]$. Without
loss of generality, one can pick $g$ to be non-negative and of mean
$1$, which allows us to define $\nu=\mu\cdot g$. Check then that
$\mathbf{Cov}\left[f\left(X\right),g\left(X\right)\right]=\nu\left(f\right)-\mu\left(f\right)$.
By the $\mathcal{T}\chi$ assumption, one sees that 
\[
\left|\mathbf{Cov}\left[f\left(X\right),g\left(X\right)\right]\right|^{2}\leq V\cdot\left\Vert f\right\Vert ^{2}_{\mathrm{Lip}}\cdot\chi^{2}\left(\nu,\mu\right)=V\cdot\left\Vert f\right\Vert ^{2}_{\mathrm{Lip}}\cdot\mathbf{Var}\left[g\left(X\right)\right].
\]
 A density argument shows that this is true for all suitable $f$,
$g$. Finally, by taking a supremum over $g$ with variance bounded
by $1$, one obtains that $\mathbf{Var}\left[f\left(X\right)\right]\leq V\cdot\left\Vert f\right\Vert ^{2}_{\mathrm{Lip}}$,
i.e. that (2) holds. The converse direction follows by analogous reasoning.
\end{proof}

On the basis of this equivalence, we introduce the following definition:
\begin{defn}
\label{def:transport-chi-squared}The probability measure $\mu$ satisfies
a `Transport-Chi-Squared' ($\mathcal{T}\chi$) inequality with constant
$V$ (abbreviated as `$\mu\in\mathcal{T}\chi\left(V\right)$') if,
for all $f\in\mathcal{L}$, there holds the bound $\mathbf{Var}_{\mu}\left[f\left(X\right)\right]\leq V\cdot\left\Vert f\right\Vert ^{2}_{\mathrm{Lip}}$,
or equivalently (following Lemma \ref{lem:transport-chi-squared-equiv})
if, for all $\nu\in\mathcal{P}\left(\mathcal{X}\right)$, there holds
the bound $\mathcal{T}_{1}\left(\nu,\mu\right)^{2}\leq V\cdot\chi^{2}\left(\nu,\mu\right).$
\end{defn}

Additionally, given a Markov kernel $P$, we say that $P$ satisfies
a `local Transport-Chi-Squared Inequality' with constant $v$ if for
all $x\in\mathcal{X}$, it holds that $P\left(x,\cdot\right)\in\mathcal{T}\chi\left(v\right)$;
we will abuse notation and abbreviate this as `$P\in\mathcal{T}\chi\left(v\right)$'.

Note that in this work, we predominantly work with transport distances
of order $p=1$; we give a more detailed discussion of this point
in Section \ref{subsec:transport-chi-squared}.

\subsection{Non-Asymptotic and Asymptotic Analysis of MCMC Estimates under Contractivity
Assumptions}\label{subsec:mcmc-analysis}

We first review the setting of the standard MCMC estimators for the
integral $\pi\left(f\right)=\int\pi\left(\mathrm{d}x\right)\cdot f\left(x\right)$.
Here, one takes a sample $X_{0}\sim\pi_{0}$, then for $0<t<B+T$
iterates $X_{t}\sim P\left(X_{t-1},\cdot\right)$, and finally forms
the approximation
\[
\pi\left(f\right)\approx\widehat{F}_{B,T}=\frac{1}{T}\sum_{B\leq t<B+T}f\left(X_{t}\right),
\]
where the initial $B$ states of the Markov chain are only used to
converge towards the invariant measure, and not for estimation. Figure
\ref{fig:std-and-coupled-mcmc}(a) illustrates this MCMC estimator.

We now present some bias and variance bounds for this estimator, as
well as a central limit theorem. The first results are adapted from
\citep{joulin2010curvature}. The central limit theorem is essentially
folklore.
\begin{prop}
\label{prop:mcmc-bias-bound}Assume that $P\in\mathcal{K}_{\mathsf{d},1}\left(\kappa_{1}\right)$
for some $\kappa_{1}\in\left(0,1\right]$, that $\mathcal{T}_{1}\left(\pi_{0},\pi\right)<\infty$
and that $f$ is $1$-Lipschitz. It then holds that
\[
\left|\mathbf{E}\left[\widehat{F}_{B,T}\right]-\pi\left(f\right)\right|\leq\frac{\left(1-\kappa_{1}\right)^{B}}{\kappa_{1}\cdot T}\cdot\mathcal{T}_{1}\left(\pi_{0},\pi\right).
\]
\end{prop}

\begin{proof}
Compute that 
\begin{align*}
\mathbf{E}\left[\widehat{F}_{B,T}\right]-\pi\left(f\right) & =\mathbf{E}\left[\frac{1}{T}\sum_{B\leq t<B+T}f\left(X_{t}\right)\right]-\pi\left(f\right)\\
 & =\frac{1}{T}\sum_{B\leq t<B+T}\mathbf{E}\left[f\left(X_{t}\right)\right]-\pi\left(f\right)\\
 & =\frac{1}{T}\sum_{B\leq t<B+T}\mathbf{E}\left[P^{t}f\left(X_{0}\right)-\pi\left(P^{t}f\right)\right].
\end{align*}
By recursive application of Lemma \ref{lem:contractivity-by-lipschitz-fns},
it holds that $P^{t}f$ has Lipschitz constant $\leq\left(1-\kappa_{1}\right)^{t}$,
and so by Kantorovich duality, it follows that $\left|\mathbf{E}\left[P^{t}f\left(X_{0}\right)-\pi\left(P^{t}f\right)\right]\right|\leq\left(1-\kappa_{1}\right)^{t}\cdot\mathcal{T}_{1}\left(\pi_{0},\pi\right)$.
It hence follows that
\[
\left|\mathbf{E}\left[\widehat{F}_{B,T}\right]-\pi\left(f\right)\right|\leq\frac{1}{T}\sum_{B\leq t<B+T}\left(1-\kappa_{1}\right)^{t}\cdot\mathcal{T}_{1}\left(\pi_{0},\pi\right)\leq\frac{\left(1-\kappa_{1}\right)^{B}}{\kappa_{1}\cdot T}\cdot\mathcal{T}_{1}\left(\pi_{0},\pi\right),
\]
as claimed.
\end{proof}

\begin{prop}
\label{prop:mcmc-variance-bound}Assume that $P\in\mathcal{K}_{\mathsf{d},1}\left(\kappa_{1}\right)$
for some $\kappa_{1}\in\left(0,1\right]$, and that $P\in\mathcal{T}\chi\left(v\right)$
for some $v\in\left(0,\infty\right)$. Assume further that $\mathcal{T}_{1}\left(\pi_{0},\pi\right)<\infty$,
and that for some $V\in\left[0,\infty\right)$, it holds that $\pi_{0}\in\mathcal{T}\chi\left(V\right)$.
Finally, assume that $f$ is $1$-Lipschitz. Then, with $\sigma^{2}_{\mathrm{Lip}}=v\cdot\kappa^{-2}_{1}$,
it holds that
\[
\mathbf{Var}\left[\widehat{F}_{B,T}\right]\leq\frac{\sigma^{2}_{\textrm{Lip}}}{T}+\frac{\sigma^{2}_{\textrm{Lip}}}{\kappa_{1}\cdot T^{2}}+\frac{V}{\kappa^{2}_{1}}\cdot\frac{\left(1-\kappa_{1}\right)^{2\cdot B}}{T^{2}}.
\]
When $B=0$, this can be improved to
\[
\mathbf{Var}\left[\widehat{F}_{0,T}\right]\leq\frac{\sigma^{2}_{\textrm{Lip}}}{T}+\frac{V}{\kappa^{2}_{1}}\cdot\frac{1}{T^{2}}.
\]
\end{prop}

\begin{rem}
\label{rem:lipschitz-variance}The quantity $\sigma^{2}_{\mathrm{Lip}}=v\cdot\kappa^{-2}_{1}$
is an upper bound on the asymptotic variance of ergodic averages of
$1$-Lipschitz functions along the Markov chain. Roughly speaking,
this will be small when the `noise' introduced by each step of the
dynamics is counteracted well by the contractivity of the dynamics.
One might prefer to factorise this expression as $\sigma^{2}_{\mathrm{Lip}}=\kappa^{-1}_{1}\cdot\left(v\cdot\kappa^{-1}_{1}\right)$,
viewing the first factor as `the number of steps required for the
chain to decorrelate a constant amount' and the second factor as `the
ratio of noise injected per step to noise dissipated (by the contraction)
per step'. This is particularly useful when treating Markov chains
which arise as discretisations of continuous-time processes, where
the factor $\kappa_{1}$ will depend strongly on the step-size, but
the factor $v\cdot\kappa^{-1}_{1}$ typically remains of constant
order in the small-moves limit.
\end{rem}

\begin{proof}
A similar martingale decomposition applies here, with a bit of extra
book-keeping. Compute that
\begin{align*}
M_{s} & =\mathbf{E}\left[\widehat{F}_{B,T}\mid\mathscr{F}_{s}\right]\\
 & =\mathbf{E}\left[\frac{1}{T}\sum_{B\leq t<B+T}f\left(X_{t}\right)\mid\mathscr{F}_{s}\right]\\
 & =\begin{cases}
\frac{1}{T}\sum_{B\leq t<B+T}P^{t-s}f\left(X_{s}\right) & s<B\\
\frac{1}{T}\sum_{B\leq t<s}f\left(X_{t}\right)+\frac{1}{T}\sum_{s\leq t<B+T}P^{t-s}f\left(X_{s}\right) & B\leq s\leq B+T.
\end{cases}
\end{align*}
Observe that when viewed as a function of $X_{s}$, each of these
expressions is Lipschitz, with (abusing notation slightly)
\begin{align*}
\left\Vert M_{s}\right\Vert _{\mathrm{Lip}} & \leq\begin{cases}
\frac{1}{T}\cdot\sum_{B\leq t<B+T}\left(1-\kappa_{1}\right)^{t-s} & s<B\\
\frac{1}{T}\cdot\sum_{s\leq t<B+T}\left(1-\kappa_{1}\right)^{t-s} & B\leq s\leq B+T
\end{cases}\\
 & \leq\begin{cases}
\frac{\left(1-\kappa_{1}\right)^{B-s}}{\kappa_{1}\cdot T} & s<B\\
\frac{1}{\kappa_{1}\cdot T} & B\leq s\leq B+T.
\end{cases}
\end{align*}
As a consequence, recalling that for each $x$ it holds that $P\left(x,\cdot\right)\in\mathcal{T}\chi\left(v\right)$,
it follows that almost surely, one has the bounds
\[
\mathbf{Var}\left[M_{s}-M_{s-1}\mid\mathscr{F}_{s-1}\right]\leq\begin{cases}
v\cdot\frac{\left(1-\kappa_{1}\right)^{2\cdot\left(B-s\right)}}{\kappa^{2}_{1}\cdot T^{2}} & s<B\\
v\cdot\frac{1}{\kappa^{2}_{1}\cdot T^{2}} & B\leq s\leq B+T.
\end{cases}
\]
To resolve the case of point-mass initialisations, write now that
\begin{align*}
\mathbf{Var}_{x}\left[\widehat{F}_{B,T}\right] & =\sum_{0<s\leq B+T}\mathbf{E}_{x}\left[\mathbf{Var}\left[M_{s}-M_{s-1}\mid\mathscr{F}_{s-1}\right]\right]\\
 & =\sum_{0<s<B}\mathbf{E}_{x}\left[\mathbf{Var}\left[M_{s}-M_{s-1}\mid\mathscr{F}_{s-1}\right]\right]+\sum_{B\leq s<B+T}\mathbf{E}_{x}\left[\mathbf{Var}\left[M_{s}-M_{s-1}\mid\mathscr{F}_{s-1}\right]\right]\\
 & \leq\sum_{0<s<B}v\cdot\frac{\left(1-\kappa_{1}\right)^{2\cdot\left(B-s\right)}}{\kappa^{2}_{1}\cdot T^{2}}+\sum_{B\leq s<B+T}v\cdot\frac{1}{\kappa^{2}_{1}\cdot T^{2}}\\
 & =\frac{v}{\kappa^{2}_{1}\cdot T}\cdot\left\{ \sum_{0<s<B}\frac{\left(1-\kappa_{1}\right)^{2\cdot\left(B-s\right)}}{T}+1\right\} \\
 & \leq\frac{\sigma^{2}_{\mathrm{Lip}}}{T}\cdot\begin{cases}
1 & B=0\\
1+\frac{1}{\kappa_{1}\cdot T} & B>0
\end{cases},
\end{align*}
where the bound in the second branch follows by direct computation.
For diffuse initialisations, use the Law of Total Variance to write
that
\[
\mathbf{Var}\left[\widehat{F}_{B,T}\right]=\mathbf{E}\left[\mathbf{Var}_{x}\left[\widehat{F}_{B,T}\right]\right]+\mathbf{Var}\left[\mathbf{E}_{x}\left[\widehat{F}_{B,T}\right]\right].
\]
Computing that $x\mapsto\mathbf{E}_{x}\left[\widehat{F}_{B,T}\right]=\frac{1}{T}\sum_{B\leq t<B+T}P^{t}f\left(x\right)$
is Lipschitz with constant $\leq\frac{1}{T}\cdot\frac{\left(1-\kappa_{1}\right)^{B}}{\kappa_{1}}$
and recalling that $\pi_{0}\in\mathcal{T}\chi\left(V\right)$, we
bound
\[
\mathbf{Var}\left[\mathbf{E}_{x}\left[\widehat{F}_{B,T}\right]\right]\leq V\cdot\left(\frac{1}{T}\cdot\frac{\left(1-\kappa_{1}\right)^{B}}{\kappa_{1}}\right)^{2}=\frac{V}{\kappa^{2}_{1}}\cdot\frac{\left(1-\kappa_{1}\right)^{2\cdot B}}{T^{2}},
\]
and the result follows.
\end{proof}

\begin{cor}
\label{cor:mcmc-clt}Under the same assumptions, a Markov chain Central
Limit Theorem holds for $\widehat{F}_{B,T}$, i.e.
\[
\text{as}\enskip T\to\infty,\qquad\sqrt{T}\cdot\left(\widehat{F}_{B,T}-\pi\left(f\right)\right)\overset{\mathrm{d}}{\to}\mathcal{N}\left(0,\sigma^{2}_{\infty}\right)
\]
for some asymptotic variance $\sigma^{2}_{\infty}\in\left[0,\sigma^{2}_{\mathrm{Lip}}\right]$.
\end{cor}

Following the above results, we discuss the cost of constructing a
standard MCMC estimator of small mean-squared error (MSE). While standard,
this discussion will be instrumental in framing our later developments.
The most relevant constants are the initial transient bias $\Delta_{0}=\mathcal{T}_{1}\left(\pi_{0},\pi\right),$
the dispersion $V$ of the initialisation, the contractivity $\kappa_{1}$
of the Markov kernel, the dispersion $v$ of the one-step kernels,
and the upper bound $\sigma^{2}_{\mathrm{Lip}}=v\cdot\kappa^{-2}_{1}$
on the asymptotic variance for $1$-Lipschitz functions. Our bounds
can be simplified as
\[
\mathsf{bias^{2}}\leq\frac{\Delta^{2}_{0}\cdot\mathrm{e}^{-2\cdot\kappa_{1}\cdot B}}{\kappa^{2}_{1}\cdot T^{2}},\qquad\mathsf{variance}\leq\frac{\sigma^{2}_{\mathrm{Lip}}}{T}+\frac{\sigma^{2}_{\mathrm{Lip}}}{\kappa_{1}\cdot T^{2}}+\frac{V}{\kappa^{2}_{1}}\cdot\frac{\mathrm{e}^{-2\cdot\kappa_{1}\cdot B}}{T^{2}}.
\]
Controlling the mean-squared error at a level of $\varepsilon^{2}>0$
requires controlling the variance and the squared bias at this level.
Controlling the first term of the variance requires $T\gtrsim\sigma^{2}_{\mathrm{Lip}}\cdot\varepsilon^{-2}$;
that is, one must collect enough samples to resolve the asymptotic
variance of the estimator even when initialised at equilibrium. The
second term in the variance will be sub-dominant when $T\gtrsim\kappa^{-1}_{1}$.
The third term in the variance will be sub-dominant when $V,$ i.e.
the dispersion of the initialisation, is not excessive. (Initialising
at a point allows one to take $V=0$.) To control the squared bias,
it suffices to take $B\gtrsim\kappa^{-1}_{1}\cdot\log\left(\Delta_{0}\cdot\varepsilon^{-1}\right)$.
Overall, under the quite reasonable assumption that $V\cdot\Delta^{-2}_{0}\in\mathcal{O}\left(1\right)$,
one controls the mean-squared error to order $\varepsilon^{2}$ by
taking parameters on the order of 
\[
\left(B,T\right)\sim\left(\frac{1}{\kappa_{1}}\cdot\log\left(\frac{\Delta_{0}}{\varepsilon}\right),\max\left\{ \frac{\sigma^{2}_{\mathrm{Lip}}}{\varepsilon^{2}},\frac{1}{\kappa_{1}}\right\} \right),
\]
and with a computational cost on the order of
\[
\mathsf{cost}\leq\mathcal{O}\left(\max\left\{ \frac{1}{\kappa_{1}}\cdot\log\left(\frac{\Delta_{0}}{\varepsilon}\right),\frac{\sigma^{2}_{\mathrm{Lip}}}{\varepsilon^{2}},\frac{1}{\kappa_{1}}\right\} \right).
\]
With the caveat that the relationship between $\kappa_{1}$ and $v$
is case-specific, in typical applications the second of the three
terms will dominate, so it is reasonable to describe the cost of standard
MCMC as $\mathcal{O}\left(v\cdot\kappa^{-2}_{1}\cdot\varepsilon^{-2}\right)$.

\subsection{Non-Asymptotic and Asymptotic Analysis of the CLUE}\label{subsec:clue-analysis}

\begin{figure}
\centering
\includegraphics[width=1\textwidth]{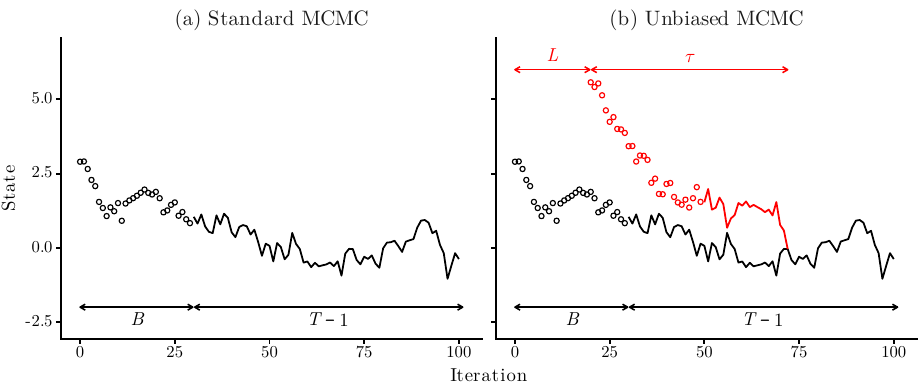}

\caption{Illustration of (a) standard and (b) unbiased MCMC. Here $(L,B,T,\tau)=(20,30,71,52)$
and samples were generated from the model of Section \ref{subsec:example-ar1}.
The primary chain $X$ is shown in black, the auxiliary chain $Y$
is shown in red, and we track the iterations of the primary chain.
Samples used for estimation are connected using solid lines, while
samples discarded as burn-in are labeled using hollow points. For
unbiased MCMC, iterates in the red time segment $(L,L+\tau]$ of length
$\tau$ are generated using the coupling kernel $\check{P}$. All
other iterates are generated using the base kernel $P$.}\label{fig:std-and-coupled-mcmc}
\end{figure}

We now present a generalisation of the method introduced in \citet{jacob2020unbiased}.
Given a base Markov kernel $P$ of interest, we assume access to a
coupling kernel $\check{P}$ on $\mathcal{X}\times\mathcal{X}$ for
which
\[
\forall\left(x,y\right)\in\mathcal{X}\times\mathcal{X},\qquad\check{P}\left(\left(x,y\right),\cdot\right)\in\Gamma\left(P\left(x,\cdot\right),P\left(y,\cdot\right)\right).
\]

The method operates as follows. Specify parameters $\left(L,B,T\right)$
and a distance tolerance $\delta\geq0$. Initialise a primary chain
$X_{0}\sim\pi_{0}$ and, for $0<t\leq L,$ propagate it according
to the base kernel $X_{t}\sim P\left(X_{t-1},\cdot\right)$. Initialise
an auxiliary chain $Y_{0}\sim\pi_{0}$. For $t>L,$ propagate the
chains in tandem using the coupled kernel $\left(X_{t},Y_{t-L}\right)\sim\check{P}\left(\left(X_{t-1},Y_{t-L-1}\right),\cdot\right)$
until the $\delta$-coalescence event $\tau_{\delta}=\inf\left\{ t:\mathsf{d}\left(X_{t+L},Y_{t}\right)\leq\delta\right\} $
has been recorded. Finally, for $t>\tau_{\delta}+L$ continue propagating
$X_{t}\sim P\left(X_{t-1},\cdot\right)$ according to the base kernel
until $t\ge B+T-1.$

The method outputs the approximation
\begin{align*}
\pi\left(f\right) & \approx\widehat{F}^{(\delta)}_{L,B,T}=\widetilde{F}_{B,T}+\Delta\widehat{F}^{\left(\delta\right)}_{L,B,T}\\
\widetilde{F}_{B,T} & =\frac{1}{T}\sum_{B\leq t<B+T}f\left(X_{t}\right)\\
\Delta\widehat{F}^{\left(\delta\right)}_{L,B,T} & =\frac{1}{T}\sum_{B\leq t<\tau_{\delta}}w_{t}\left(L,B,T\right)\cdot\left\{ f\left(X_{t+L}\right)-f\left(Y_{t}\right)\right\} =\frac{1}{T}\sum_{B\le t<B+T}\Delta\widehat{F}^{\left(\delta\right)}_{L,t,1},
\end{align*}
where the weights $w_{t}$ are given by $w_{t}\left(L,B,T\right)=\sum_{B\le s<B+T}\mathbf{1}\left[s\le t,\ s\equiv t\mod L\right]$.
Broadly speaking, the former expression is more useful for practical
computations, while the latter is more useful for theoretical analysis,
as will become clear shortly.

We refer to this as the `Coalescing, Lagged, Unbiased Estimator' (CLUE),
noting with the benefit of hindsight that the prevalent terminology
of `Unbiased MCMC' might accurately refer to a larger class of procedures
\citep{glynn2014exact,rhee2015unbiased}. The debiasing term $\Delta\widehat{F}^{\left(\delta\right)}_{L,B,T}$
is formally justified by a truncating telescoping series expansion
and a time-average; see Section 2.3 of \citet{atchade2026unbiased}
for details. Figure \ref{fig:std-and-coupled-mcmc}(b) illustrates
the CLUE.
\begin{rem}
While the usual unbiased formulation of this methodology corresponds
to $\delta=0$, the more permissive setting of $\delta>0$ is cleaner
to analyze. Readers familiar with the methodology may be concerned
that choosing $\delta>0$ might always introduce bias; we elaborate
in Section \ref{subsec:positive-delta} how an appropriate choice
of metric allows us to painlessly tackle the unbiased case while retaining
$\delta>0$.
\end{rem}

\begin{figure}
\centering
\includegraphics[width=0.7\textwidth]{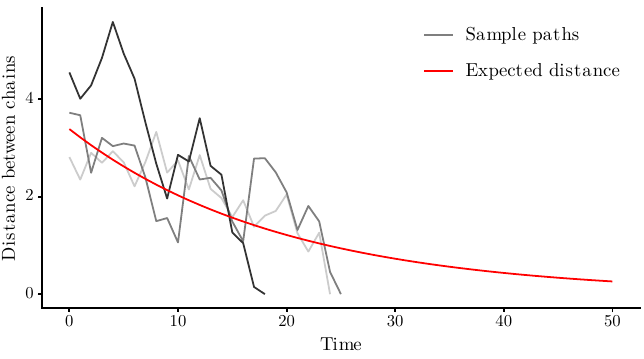}

\caption{Illustration of a pair of Markov chains which contract on average.
Here the metric is Euclidean and samples were generated from the model
of Section \ref{subsec:example-ar1}. We see that the expected distance
between chains decreases at a steady exponential rate over time. Meanwhile,
the dynamics of each single sample path is remarkably rich, with substantial
variation across time and eventual coalescence.}\label{fig:contractive-chains}
\end{figure}

We now present some bounds on the performance of this estimator. The
core argument is that the second moment of $\Delta\widehat{F}^{\left(\delta\right)}_{L,B,T}$
can be controlled well under the assumption that the coupled kernel
$\check{P}$ is contracting well. The remaining term $\widetilde{F}_{B,T}$
is a standard MCMC estimator, and hence is well-understood. We consider
contractivity in the following sense: given $p\geq1$, we say that
the coupled Markov kernel $\check{P}$ has order-$p$ contractivity
constant $\check{\kappa}_{p}\in\left(0,1\right]$ if
\[
\forall x,y\in\mathcal{X},\qquad\mathbf{E}\left[\mathsf{d}\left(X,Y\right)^{p}\right]\leq\left(1-\check{\kappa}_{p}\right)^{p}\cdot\mathsf{d}\left(x,y\right)^{p},
\]
where the expectation is taken with respect to $\check{P}\left(\left(x,y\right),\cdot\right)$.
We abbreviate this notion of contractivity as `$\check{P}\in\check{\mathcal{K}}_{\mathsf{d},p}\left(\check{\kappa}_{p}\right)$'.
Figure \ref{fig:contractive-chains} illustrates the dynamics of a
contractive coupling of Markov chains. Analogously to how the previously-presented
standard bounds depend on the expected initial distance to stationarity
$\Delta_{0}$, our bounds will also depend on the expected distance
$\Delta^{\left(1\right)}_{0}:=\mathbf{E}\left[\mathsf{d}\left(X_{L},Y_{0}\right)\right]$
between the two coupled chains when they first start to move in tandem,
and the expected square $\Delta^{\left(2\right)}_{0}:=\mathbf{E}\left[\mathsf{d}\left(X_{L},Y_{0}\right)^{2}\right]$. 

Our first result bounds the bias of the CLUE, focusing entirely on
its $\delta$-dependence. Although our interest is primarily in the
case where the method effectively uses $\delta=0$, in which case
the chains coalesce exactly and the estimator is entirely unbiased,
we anticipate that our bound may be of interest in settings where
exact coalescence is difficult to achieve.
\begin{prop}
\label{prop:clue-bias-bound}Assume that $\check{P}\in\check{\mathcal{K}}_{\mathsf{d},1}\left(\check{\kappa}_{1}\right)$
for some $\check{\kappa}_{1}\in\left(0,1\right]$, and that $f$ is
$1$-Lipschitz. It then holds that 
\[
\left|\mathbf{E}\left[\widehat{F}^{\left(\delta\right)}_{L,B,T}\right]-\pi\left(f\right)\right|\leq\delta\cdot\frac{\left\lfloor T/L\right\rfloor +1}{\check{\kappa}_{1}\cdot T}\leq\frac{\delta}{\check{\kappa}_{1}}\cdot\left\{ \frac{1}{L}+\frac{1}{T}\right\} .
\]
In particular, if $\delta=0$, then $\mathbf{E}\left[\widehat{F}^{\left(0\right)}_{L,B,T}\right]=\pi\left(f\right)$.
\end{prop}

\begin{proof}
Note that we can write $\widehat{F}^{\left(\delta\right)}_{L,B,T}=\frac{1}{T}\sum_{B\le t<B+T}\widehat{F}^{\left(\delta\right)}_{L,t,1}$.
Observe that the un-truncated estimator
\[
\widehat{F}^{\left(0\right)}_{L,t,1}=f\left(X_{t}\right)+\sum_{i\ge0}\left\{ f\left(X_{t+(i+1)L}\right)-f\left(Y_{t+iL}\right)\right\} 
\]
has no difficulty converging, since the Lipschitzness of $f$ ensures
that the terms are exponentially decaying in expectation. Arguments
analogous to those of \citet{jacob2020unbiased} establish that $\mathbf{E}\left[\widehat{F}^{\left(0\right)}_{L,t,1}\right]=\pi\left(f\right)$
for all $t\ge0,$ hence $\mathbf{E}\left[\widehat{F}^{\left(0\right)}_{L,B,T}\right]=\pi\left(f\right),$
so we can simply consider the difference between $\widehat{F}^{(0)}_{L,B,T}$
and $\widehat{F}^{(\delta)}_{L,B,T}$: 
\begin{align*}
\widehat{F}^{\left(0\right)}_{L,B,T}-\widehat{F}^{\left(\delta\right)}_{L,B,T} & =\frac{1}{T}\sum_{B\le t<B+T}\sum_{s\geq\max\left\{ \tau_{\delta},t\right\} }\left\{ f\left(X_{s+L}\right)-f\left(Y_{s}\right)\right\} \cdot\mathbf{1}\left\{ s\equiv t\bmod L\right\} .
\end{align*}
We now recall that $\mathsf{d}\left(X_{t+L},Y_{t}\right)\leq\delta$
almost surely for $t=\tau_{\delta}$. The contractivity of the kernels
ensures that (writing $\mathscr{F}^{\delta}$ for the sigma-algebra
corresponding to all events up to and including this $\delta$-coalescence
event) for each term $s\geq\tau_{\delta}$, we can bound
\[
\left|\mathbf{E}\left[f\left(X_{s+L}\right)-f\left(Y_{s}\right)\mid\mathscr{F}^{\delta}\right]\right|\leq\delta\cdot\left(1-\check{\kappa}_{1}\right)^{s-\tau_{\delta}}.
\]
Therefore, by the triangle inequality and the geometric series formula,
the absolute expected distance is controlled as
\[
\left|\mathbf{E}\left[\widehat{F}^{(0)}_{L,B,T}-\widehat{F}^{(\delta)}_{L,B,T}\mid\mathscr{F}^{\delta}\right]\right|\leq\frac{\delta}{T}\cdot\sum_{B\le t<B+T}\frac{\left(1-\check{\kappa}_{1}\right)^{(t-\tau_{\delta})\bmod L}}{1-(1-\check{\kappa}_{1})^{L}}.
\]
At worst, the exponents in the inner sum traverse $\left\lfloor T/L\right\rfloor $
full cycles of the remainders $\left\{ 0,1,\ldots,L-1\right\} $ and
one partial cycle of length $T\bmod L$. It follows that 
\[
\left|\mathbf{E}\left[\widehat{F}^{(0)}_{L,B,T}-\widehat{F}^{(\delta)}_{L,B,T}\right]\right|\leq\frac{\delta}{T}\cdot\frac{1}{1-\left(1-\check{\kappa}_{1}\right)^{L}}\cdot\left(\left\lfloor T/L\right\rfloor \cdot\frac{1-\left(1-\check{\kappa}_{1}\right)^{L}}{\check{\kappa}_{1}}+\frac{1-\left(1-\check{\kappa}_{1}\right)^{T\bmod L}}{\check{\kappa}_{1}}\right),
\]
and the result follows.
\end{proof}

The next proposition bounds the second moment of the bias-correction
term. This result differs from the others in that it assumes a somewhat
stronger notion of contractivity than we consider elsewhere in the
paper, working with $\check{\kappa}_{2}\leq\check{\kappa}_{1}\leq\kappa_{1}$. 
\begin{prop}
\label{prop:clue-correction-bound}Assume that $\check{P}\in\check{\mathcal{K}}_{\mathsf{d},2}\left(\check{\kappa}_{2}\right)$
for some $\check{\kappa}_{2}\in\left(0,1\right]$, and that $f$ is
$1$-Lipschitz. It then holds that 
\[
\mathbf{E}\left[\left|\Delta\widehat{F}^{\left(\delta\right)}_{L,B,T}\right|^{2}\right]\leq\frac{1}{T^{2}}\cdot\frac{\left(1-\check{\kappa}_{2}\right)^{2\cdot B}}{\check{\kappa}^{2}_{2}}\cdot\left(\frac{1-\left(1-\check{\kappa}_{2}\right)^{T}}{1-\left(1-\check{\kappa}_{2}\right)^{L}}\right)^{2}\cdot\Delta^{\left(2\right)}_{0}.
\]
\end{prop}

\begin{proof}
By the Cauchy--Schwarz inequality,
\begin{align*}
\mathbf{E}\left[\left|\Delta\widehat{F}^{\left(\delta\right)}_{L,B,T}\right|^{2}\right] & =\mathbf{E}\left[\left|\frac{1}{T}\sum_{B\le t<B+T}\Delta\widehat{F}^{\left(\delta\right)}_{L,t,1}\right|^{2}\right]\\
 & \le\frac{1}{T^{2}}\cdot\left\{ \sum_{B\le t<B+T}\mathbf{E}\left[\left(\Delta\widehat{F}^{\left(\delta\right)}_{L,t,1}\right)^{2}\right]^{1/2}\right\} ^{2}.
\end{align*}
Next, by the Lipschitz property of $f,$ calculate that 

\begin{align*}
\mathbf{E}\left[\left(\Delta\widehat{F}^{\left(\delta\right)}_{L,t,1}\right)^{2}\right] & \le\sum_{i,j\ge0}\mathbf{E}\left[\mathsf{d}\left(X_{t+(i+1)L},Y_{t+iL}\right)\cdot\mathsf{d}\left(X_{t+(j+1)L},Y_{t+jL}\right)\right]\\
 & =\sum_{i\ge0}\mathbf{E}\left[\mathsf{d}\left(X_{t+(i+1)L},Y_{t+iL}\right)^{2}\right]\\
 & \qquad+2\cdot\sum_{j>i\ge0}\mathbf{E}\left[\mathsf{d}\left(X_{t+(i+1)L},Y_{t+iL}\right)\cdot\mathsf{d}\left(X_{t+(j+1)L},Y_{t+jL}\right)\right].
\end{align*}
For the second term, note first that by Jensen’s inequality, the assumed
order-two contraction implies order-one contraction with constant
$\check{\kappa}_{2}$, and hence we may take $\check{\kappa}_{1}\ge\check{\kappa}_{2}$.
Calculate then for $t,u\ge0$ that
\begin{align*}
\mathbf{E}\left[\mathsf{d}\left(X_{t+L},Y_{t}\right)\cdot\mathsf{d}\left(X_{u+L},Y_{u}\right)\right] & =\mathbf{E}\left[\mathbf{E}\left[\mathsf{d}\left(X_{t+L},Y_{t}\right)\cdot\mathsf{d}\left(X_{u+L},Y_{u}\right)\right.\right.\\
 & \qquad\qquad\left.\left.\mid\mathscr{F}_{\min\left\{ t,u\right\} }\right]\right]\\
 & =\mathbf{E}\left[\mathbf{E}\left[\mathsf{d}\left(X_{\min\left\{ t,u\right\} +L},Y_{\min\left\{ t,u\right\} }\right)\cdot\mathsf{d}\left(X_{\max\left\{ t,u\right\} +L},Y_{\max\left\{ t,u\right\} }\right)\right.\right.\\
 & \qquad\qquad\left.\left.\mid\mathscr{F}_{\min\left\{ t,u\right\} }\right]\right]\\
 & \leq(1-\check{\kappa}_{1})^{|t-u|}\cdot\mathbf{E}\left[\mathsf{d}\left(X_{\min\left\{ t,u\right\} +L},Y_{\min\left\{ t,u\right\} }\right)^{2}\right].
\end{align*}
Plugging this into the previous expression, then summing the geometric
series, and finally using the $\mathrm{L}^{2}$-contractivity of the
coupling,
\begin{align*}
\mathbf{E}\left[\left(\Delta\widehat{F}^{\left(\delta\right)}_{L,t,1}\right)^{2}\right] & \le\sum_{i\ge0}\mathbf{E}\left[\mathsf{d}\left(X_{t+(i+1)L},Y_{t+iL}\right)^{2}\right]+2\cdot\sum_{j>i\ge0}\left(1-\check{\kappa}_{1}\right)^{(j-i)\cdot L}\cdot\mathbf{E}\left[\mathsf{d}\left(X_{t+(i+1)L},Y_{t+iL}\right)^{2}\right]\\
 & =\frac{1+\left(1-\check{\kappa}_{1}\right)^{L}}{1-\left(1-\check{\kappa}_{1}\right)^{L}}\cdot\sum_{i\ge0}\mathbf{E}\left[\mathsf{d}\left(X_{t+(i+1)L},Y_{t+iL}\right)^{2}\right]\\
 & \le\frac{1+\left(1-\check{\kappa}_{1}\right)^{L}}{1-\left(1-\check{\kappa}_{1}\right)^{L}}\cdot\sum_{i\ge0}\left(1-\check{\kappa}_{2}\right)^{2\cdot\left(t+i\cdot L\right)}\cdot\mathbf{E}\left[\mathsf{d}\left(X_{L},Y_{0}\right)^{2}\right]\\
 & =\frac{1+\left(1-\check{\kappa}_{1}\right)^{L}}{1-\left(1-\check{\kappa}_{1}\right)^{L}}\cdot\frac{\left(1-\check{\kappa}_{2}\right)^{2\cdot t}}{1-\left(1-\check{\kappa}_{2}\right)^{2\cdot L}}\cdot\Delta^{\left(2\right)}_{0}.
\end{align*}
Plugging this expression into the first inequality of the proof provides
that
\begin{align*}
\mathbf{E}\left[\left|\Delta\widehat{F}^{\left(\delta\right)}_{L,B,T}\right|^{2}\right] & \le\frac{1}{T^{2}}\cdot\frac{1+\left(1-\check{\kappa}_{1}\right)^{L}}{1-\left(1-\check{\kappa}_{1}\right)^{L}}\cdot\frac{\left\{ \sum_{B\le t<B+T}\left(1-\check{\kappa}_{2}\right)^{t}\right\} ^{2}}{1-\left(1-\check{\kappa}_{2}\right)^{2\cdot L}}\cdot\Delta^{\left(2\right)}_{0}\\
 & =\frac{1}{T^{2}}\cdot\frac{1+\left(1-\check{\kappa}_{1}\right)^{L}}{1-\left(1-\check{\kappa}_{1}\right)^{L}}\cdot\frac{\left\{ 1-\left(1-\check{\kappa}_{2}\right)^{T}\right\} ^{2}}{1-\left(1-\check{\kappa}_{2}\right)^{2\cdot L}}\cdot\frac{\left(1-\check{\kappa}_{2}\right)^{2\cdot B}}{\check{\kappa}^{2}_{2}}\cdot\Delta^{\left(2\right)}_{0}.
\end{align*}
The claimed result follows by using $\check{\kappa}_{2}\leq\check{\kappa}_{1}$
and simplifying.
\end{proof}

\begin{cor}
\label{cor:clue-variance-bound}Under the combined assumptions of
Propositions \ref{prop:mcmc-variance-bound} and \ref{prop:clue-correction-bound},
it holds that
\[
\mathbf{Var}\left[\widehat{F}^{\left(\delta\right)}_{L,B,T}\right]\leq2\cdot\left\{ \frac{\sigma^{2}_{\mathrm{Lip}}}{T}+\frac{\sigma^{2}_{\mathrm{Lip}}}{\kappa_{1}\cdot T^{2}}+\frac{V}{\kappa^{2}_{1}}\cdot\frac{\left(1-\kappa_{1}\right)^{2\cdot B}}{T^{2}}\right\} +2\cdot\frac{1}{T^{2}}\cdot\frac{\left(1-\check{\kappa}_{2}\right)^{2\cdot B}}{\check{\kappa}^{2}_{2}}\cdot\left(\frac{1-\left(1-\check{\kappa}_{2}\right)^{T}}{1-\left(1-\check{\kappa}_{2}\right)^{L}}\right)^{2}\cdot\Delta^{\left(2\right)}_{0}.
\]
\end{cor}

\begin{proof}
From Propositions \ref{prop:mcmc-variance-bound} and \ref{prop:clue-correction-bound},
we recall that
\begin{align*}
\mathbf{Var}\left[\widehat{F}_{B,T}\right] & \leq\frac{\sigma^{2}_{\mathrm{Lip}}}{T}+\frac{\sigma^{2}_{\mathrm{Lip}}}{\kappa_{1}\cdot T^{2}}+\frac{V}{\kappa^{2}_{1}}\cdot\frac{\left(1-\kappa_{1}\right)^{2\cdot B}}{T^{2}}\\
\mathbf{Var}\left[\Delta\widehat{F}^{\left(\delta\right)}_{L,B,T}\right]\leq\mathbf{E}\left[\left|\Delta\widehat{F}^{\left(\delta\right)}_{L,B,T}\right|^{2}\right] & \leq\frac{1}{T^{2}}\cdot\frac{\left(1-\check{\kappa}_{2}\right)^{2\cdot B}}{\check{\kappa}^{2}_{2}}\cdot\left(\frac{1-\left(1-\check{\kappa}_{2}\right)^{T}}{1-\left(1-\check{\kappa}_{2}\right)^{L}}\right)^{2}\cdot\Delta^{\left(2\right)}_{0}.
\end{align*}
Applying Young's inequality, i.e. $\left(a+b\right)^{2}\leq2\cdot\left(a^{2}+b^{2}\right)$,
the result follows.
\end{proof}

Our next result provides bounds on the runtime of the CLUE procedure.
We here measure the runtime by simply counting the number of times
that either $P$ or $\check{P}$ is called, justified by the fact
that the cost of $\check{P}$ is typically only a constant factor
larger than that of $P$. We set $B+T>L$, as done in practice, since
otherwise one could reduce variance by increasing $T$ at no additional
simulation cost.
\begin{prop}
\label{prop:clue-cost-bound}Under the same assumptions, when $B+T>L$
and $\delta>0$, the total time required to compute $\widehat{F}^{\left(\delta\right)}_{L,B,T}$
satisfies, for each integer $h\geq0,$ 
\[
\mathbf{P}\left(\mathrm{cost}\left(\widehat{F}^{\left(\delta\right)}_{L,B,T}\right)>B+T+h\right)\leq\left(1-\check{\kappa}_{1}\right)^{B+T-L+h}\cdot\frac{\Delta^{\left(1\right)}_{0}}{\delta}.
\]
In particular, for $\alpha\in\left(0,1\right)$, it holds with probability
$\geq1-\alpha$ that 
\[
\mathrm{cost}\left(\widehat{F}^{\left(\delta\right)}_{L,B,T}\right)\le L+B+T+\frac{1}{\check{\kappa}_{1}}\cdot\max\left\{ 0,\log\left(\frac{\Delta^{\left(1\right)}_{0}}{\alpha\cdot\delta}\right)\right\} .
\]
\end{prop}

\begin{proof}
Counting the total number of calls to $P$ and $\check{P},$ the run-time
of the algorithm is $\max\left\{ \tau_{\delta}+L,B+T-1\right\} .$
Therefore,
\[
\mathbf{P}\left(\textrm{cost}\left(\widehat{F}^{\left(\delta\right)}_{L,B,T}\right)>B+T+h\right)=\mathbf{P}\left(\tau_{\delta}+L>B+T+h\right),
\]
and it suffices to control the tails of $\tau_{\delta}.$ Now, note
that $\left\{ \tau_{\delta}>t\right\} \implies\left\{ \mathsf{d}\left(X_{t+L},Y_{t}\right)>\delta\right\} $,
and check that 
\[
\mathbf{E}\left[\mathsf{d}\left(X_{t+L},Y_{t}\right)\right]\leq\left(1-\check{\kappa}_{1}\right)^{t}\cdot\mathbf{E}\left[\mathsf{d}\left(X_{L},Y_{0}\right)\right]=\left(1-\check{\kappa}_{1}\right)^{t}\cdot\Delta^{\left(1\right)}_{0}.
\]
Markov's inequality then provides that
\[
\mathbf{P}\left(\tau_{\delta}>t+h\right)\le\mathbf{P}\left(\mathsf{d}\left(X_{t+h+L},Y_{t+h}\right)>\delta\right)\le\left(1-\check{\kappa}_{1}\right)^{t+h}\cdot\frac{\Delta^{\left(1\right)}_{0}}{\delta}.
\]
Substituting $t=B+T-L$ concludes the proof of the first statement.
The second statement follows by use of the inequality $1-\check{\kappa}_{1}\leq\exp\left(-\check{\kappa}_{1}\right)$
and simple algebraic inversion.
\end{proof}

The same proof, applied directly to $\ensuremath{\tau_{\delta}}$,
gives the corresponding high-probability coalescence-time bound; we
omit the details.

\section{Discussion of Results}\label{sec:theory-discussion}

\subsection{Practical Implications}\label{subsec:implications-of-bounds}

We discuss how one should set the parameters $(L,B,T)$ of the CLUE
in practice, entertaining the possibility that we know all of the
terms involved in the upper bound of Corollary \ref{cor:clue-variance-bound}.
The first efficiency consideration is controlling the variance to
order $\varepsilon^{2}.$ To control the standard MCMC term we can
adopt the recommendations obtained in Section \ref{subsec:mcmc-analysis},
and to control the variance of the remaining corrective term it suffices
to take $L,T\gtrsim\check{\kappa}^{-1}_{2}$ and $B\gtrsim\check{\kappa}^{-1}_{2}\cdot\log\left(\sqrt{\Delta^{\left(2\right)}_{0}}\cdot\varepsilon^{-1}\right)$.
Thus, provided that $\frac{V}{\Delta^{2}_{0}}\in\mathcal{O}\left(1\right)$,
the parametrisation
\[
\left(L,B,T\right)\sim\left(\frac{1}{\check{\kappa}_{2}},\max\left\{ \frac{1}{\kappa_{1}}\cdot\log\left(\frac{\Delta_{0}}{\varepsilon}\right),\frac{1}{\check{\kappa}_{2}}\cdot\log\left(\frac{\sqrt{\Delta^{\left(2\right)}_{0}}}{\varepsilon}\right),0\right\} ,\max\left\{ \frac{\sigma^{2}_{\mathrm{Lip}}}{\varepsilon^{2}},\frac{1}{\kappa_{1}},\frac{1}{\check{\kappa}_{2}}\right\} \right),
\]
controls the variance of the unbiased estimator at order $\varepsilon^{2}$.

The second efficiency consideration is the random run-time. With our
above recommendations and with $T\ge L,$ by Proposition \ref{prop:clue-cost-bound}
the run-time can be controlled as
\[
\mathbf{P}\left(\text{\ensuremath{\mathrm{cost}\left(\widehat{F}^{(\delta)}_{L,B,T}\right)}}\geq B+T\right)\leq\frac{\varepsilon}{\delta},
\]
with an exponentially decaying tail thereafter. With very high probability,
one can therefore ensure that the run-time of the algorithm is essentially
deterministic at $B+T$.

In the high-accuracy regime where $\varepsilon$ is small, $\varepsilon$-dependent
terms dominate and so the CLUE has variance $\mathcal{O}\left(\varepsilon^{2}\right)$
with cost $\mathcal{O}\left(\sigma^{2}_{\mathrm{Lip}}\cdot\varepsilon^{-2}\right)$.
Our overall message is therefore that well-tuned CLUE is essentially
as efficient as standard MCMC while additionally being unbiased.

The companion work \citet{papp2026reliable} develops practical and
automatic tuning guidelines, stemming from these considerations.
\begin{rem}
The above tuning recommendation sets the time-lag $L$ relatively
large. For the initial version \citep{jacob2020unbiased} of the CLUE
which fixed $L=1$, we can control the variance by setting either
$B\gtrsim\check{\kappa}^{-1}_{2}\cdot\log\left(\sqrt{\Delta^{\left(2\right)}_{0}}\cdot\varepsilon^{-1}\cdot\check{\kappa}^{-2}_{2}\right)$
or $T\gtrsim\check{\kappa}^{-2}_{2}$. In this regard, there is an
efficiency penalty associated with choosing small lags, which must
be offset by a corresponding increase in burn-in or integration time.
\end{rem}

\subsubsection{Parallel Implementations}

When running $M$ independent replications of the CLUE in parallel,
the total run-time is determined by the replicate that is slowest
to coalesce. This run-time nevertheless remains well-controlled. Let
$\tau^{m}_{\delta}$ denote the $\delta$-coalescence time of replicate
$m\in\left\llbracket M\right\rrbracket .$ By following the preceding
advice and specifically choosing parameters\footnote{This also ensures that coalescence is likely to have occurred before
samples are collected for the debiasing term.} so that $\mathbf{E}\left[\mathsf{d}\left(X_{B+L},Y_{B}\right)\right]=\theta\cdot\delta$
for some $\theta\in\left(0,1\right)$, a union bound provides
\begin{align*}
\mathbf{P}\left(\max_{m\in\left\llbracket M\right\rrbracket }\tau^{m}_{\delta}\leq B+\check{\kappa}^{-1}_{1}\cdot\log\left(\frac{M\cdot\theta}{\alpha}\right)\right) & \ge1-\alpha,
\end{align*}
so the random part of the procedure is still often a sub-dominant
cost relative to $B+T.$ Waiting for the slowest replicate will therefore
not slow the procedure down by much, particularly when coalescence
occurs rapidly or when we run relatively long chains.

Further insight can be gleaned by thinking of $M$ as fixed and large,
and analysing how computational effort should be re-allocated in order
to control the mean-squared error at a nominal level $\varepsilon^{2}$.
Focusing on the unbiased case, replication decreases the variance
by a factor of $M$, and so we can simply take each of our previous
estimates and replace $\varepsilon$ by $\varepsilon\cdot\sqrt{M}$
in all instances. After some simplifications, this leads to a recommendation
of 
\[
\left(L,B,T\right)\sim\left(\frac{1}{\check{\kappa}_{2}},\max\left\{ \frac{1}{\kappa_{1}}\cdot\log\left(\frac{\Delta_{0}}{\varepsilon\cdot\sqrt{M}}\right),\frac{1}{\check{\kappa}_{2}}\cdot\log\left(\frac{\sqrt{\Delta^{\left(2\right)}_{0}}}{\varepsilon\cdot\sqrt{M}}\right),0\right\} ,\max\left\{ \frac{\sigma^{2}_{\mathrm{Lip}}}{\varepsilon^{2}\cdot M},\frac{1}{\kappa_{1}},\frac{1}{\check{\kappa}_{2}}\right\} \right).
\]
In particular, for sufficiently large $M$ (the `highly-parallel'
regime), one can in principle take $B=0$, and take $L\sim T\sim\check{\kappa}^{-1}_{2}$,
i.e. run each pair of coupled chains long enough to each collect a
constant number of `effective samples', and then reduce variance by
averaging. Note that the implementation of the method requires us
to observe coalescence of two chains from distinct initialisations,
and so any `reasonable' choice for these hyperparameters will incur
a computational effort of at least $\sim\kappa^{-1}$ per chain; we
see that in this parallel setting, one needn't incur much more than
$\kappa^{-1}$ either.

This also helps to clarify some basic features of the CLUE method
as a whole: while the debiasing construction supplies unbiased estimators
under relatively mild assumptions, from a practical perspective, this
is no substitute for effective convergence of the underlying Markov
chain.

\subsection{On Our Assumptions}\label{subsec:assumptions}

A reasonable reaction would be to think of our underlying contractivity
assumptions as rather restrictive, particularly if one has specific
ground metrics in mind (such as Euclidean or discrete). However, a
key consideration is that our results are agnostic to the specific
metric under consideration: contractivity in \emph{any} metric is
sufficient to derive non-trivial guarantees. From this point of view,
contractivity assumptions are substantially more flexible. Indeed,
there are results which establish equivalence between exponential
ergodicity and conditions of drift-and-minorisation \citep{roberts1997geometric},
as well as results which establish equivalence between drift-and-minorisation
conditions and contractivity \citep{hairer2011yet}. This suggests
that any process converging fast enough should be contracting in some
metric, if perhaps a slightly exotic one. In this regard, our contractivity
assumptions simply reflect that we want our base Markov chain to be
one which mixes exponentially well, which is surely reasonable in
this algorithmic context.

Moreover, our assumptions are quite natural from a qualitative standpoint.
The methodology in question has coupling and coalescence in its genesis,
and the success of coalescence is intimately related to contractivity
\citep{papp2025scalable}. It stands to reason that some assumption
to the effect of `good contractivity holds on a set of large mass
under the target distribution' might suffice for the good performance
of the CLUE. Indeed, there are reasons to believe that such an assumption
might already be tantamount to a good global contractivity in a modified
metric; see Appendix \ref{subsec:local-contraction} for some elaborations
on this point. Either way, we would enthusiastically welcome additional
theoretical results which support such intuition under genuinely weaker
assumptions.

\subsection{The Matter of Positive $\delta$}\label{subsec:positive-delta}

Readers with prior experience of the CLUE might wonder how we can
handle the setting of $\delta=0,$ where exact coalescence occurs
and the estimator is unbiased, without our run-time bound diverging.
Our treatment of positive $\delta$ is motivated by the fact that,
while contractivity does guarantee that two chains can eventually
get very close to one another, it need not always be the case that
contractive chains must eventually coalesce. (Consider, for instance,
the Markov chain on $\mathbf{R}$ which at each step jumps from $X$
to $\frac{1}{2}\cdot X\pm1$ with equal probability.) Nevertheless,
exact coalescence is indeed feasible for a wide variety of MCMC algorithms
\citep{jacob2020unbiased}. How can the analysis capture this?

The key ingredient is to consider metrics with a discontinuity at
$0$: $\inf\left\{ \mathsf{d}\left(x,y\right):x\neq y\right\} =\mathsf{d}_{\mathrm{min}}>0$,
e.g. the discrete metric. The discrete character of such metrics ensures
that $\mathsf{d}\left(x,y\right)\leq\delta<\mathsf{d}_{\mathrm{min}}$
implies $x=y$: `being very close' is the same as `being in the same
place'. If our kernel satisfies a contractivity condition with respect
to such a metric, then \emph{the $\delta$-coalescing method is operationally
identical for all values of $\delta\in\left[0,\mathsf{d}_{\min}\right)$}.
This flexibility allows us to simultaneously study the bias under
$\delta=0$ and the run-time under $\delta=\mathsf{d}_{\min}-\epsilon$,
and thereby obtain informative run-time guarantees for unbiased estimators.

We provide a simple model problem that illustrates how a coupling
kernel can be shown to contract such a metric\footnote{The second author first saw such a construction detailed in unpublished
lecture notes of Aaron Smith.}. Fix a metric $\mathsf{d}_{1}$ with respect to which the coupling
kernel $\check{P}$ is known to be contractive with constant $\kappa_{1}$,
and let $\mathsf{d}_{0}$ be the discrete metric. Suppose moreover
that for some fixed radius $r>0$, under $(X,Y)\sim\check{P}((x,y),\cdot)$
with $\mathsf{d}_{1}(x,y)\le r$ it holds that
\[
\mathbf{E}\left[\mathbf{1}\left[X\neq Y\right]\right]\leq1-\alpha,\qquad\mathbf{E}\left[\mathsf{d}_{1}\left(X,Y\right)\right]\leq\rho\cdot\mathsf{d}_{1}\left(x,y\right)+\delta,
\]
with some $\rho,\delta\in[0,\infty)$ which may be greater than one.
(That is, the chains have a reasonable chance of coalescing inside
a ball, and remain reasonably close together spatially even when they
fail to coalesce.) Direct computation then shows that there exists
a `hybrid' metric $\mathsf{d}_{\eta}=\mathsf{d}_{1}+\eta\cdot\mathsf{d}_{0}$
for some explicit $\eta=\eta\left(\check{\kappa}_{1},r,\alpha,\rho,\delta\right)>0$
which is still contracted by the same dynamics; moreover, $\mathsf{d}_{\eta}\left(x,y\right)\geq\eta$
whenever $x\neq y$ and so all of our preceding discussion applies
directly. This construction is well-known in the context of `weighted
discrete' metrics and the Hairer-Mattingly approach to the drift-and-minorisation
proof strategy \citep{hairer2011yet,del2017stochastic,canizo2023harris}.
Various couplings of `one-shot' and `two-scale' character can be expected
to satisfy such conditions \citep{roberts2002one,madras2010quantitative,bou2020coupling,bou2021two,bou2024mixing,papp2025scalable}.

In the  illustrations of Section \ref{sec:examples}, we are able
to devise couplings $\check{P}\in\check{\mathcal{K}}_{\mathsf{d_{1}},1}\left(\check{\kappa}_{1}\right)$
that satisfy the alternative condition $\mathbf{E}\left[\mathbf{1}\left[X\neq Y\right]\right]\leq\rho\cdot\mathsf{d}_{1}(x,y),$
in which case one computes that $\check{P}\in\mathcal{\check{K}}_{\mathsf{d_{\eta}},1}\left(\check{\kappa}_{1}-\eta\cdot\rho\right)$
for any $\eta<\frac{\check{\kappa}_{1}}{\rho}$. Choosing $\eta=\frac{\check{\kappa}_{1}}{2\cdot\rho}$,
we see that $\check{P}\in\check{\mathcal{K}}_{\mathsf{d_{\eta}},1}\left(\frac{1}{2}\cdot\check{\kappa}_{1}\right),$
suggesting that in these settings, exact coalescence is often not
much more demanding than contractivity, even quantitatively.

\subsection{Comparison with prior work}

Prior work \citet{jacob2020unbiased,middleton2020unbiased,douc2026solving}
has derived non-asymptotic bounds on the variance and run-time of
the CLUE based on drift and minorisation conditions \citep{roberts2004general}.
While these results demonstrate the validity of the CLUE under quite
general and mild conditions, and in particular apply to both geometrically
ergodic \citep{jacob2020unbiased} and polynomially ergodic \citep{middleton2020unbiased,douc2026solving}
Markov chains, they are primarily qualitative since the constants
involved in the bounds tend to be prohibitively large. In contrast,
our bounds are sharp, but only apply to geometrically ergodic Markov
chains.

\section{Examples}\label{sec:examples}

In this section we illustrate our theoretical guarantees by studying
concrete examples of contractive Markov chains. As in practical implementations
of CLUE, we treat couplings for which exact coalescence is viable.
For purposes of exposition we consider chains that evolve at no lag,
and focus on order-$1$ contraction properties, omitting detailed
discussion of the order-$2$ contraction which is technically required
for our main results.

\subsection{Autoregressive Process}\label{subsec:example-ar1}

We here treat the standard univariate Gaussian autoregressive process
with transition kernel $P\left(x,\cdot\right)=\mathcal{N}\left(\rho\cdot x,1-\rho^{2}\right)$
(writing $\rho\in\left(0,1\right)$ for the autocorrelation parameter),
which admits invariant measure $\pi=\mathcal{N}\left(0,1\right)$. 

We consider the reflection--maximal coupling $\check{P}$ \citep{bou2020coupling,jacob2020unbiased},
which attempts to coalesce the kernels with maximal probability at
each step, and upon failure samples the Gaussian innovations antithetically.
(We provide a description of the reflection-maximal coupling in Appendix
\ref{subsec:extra-couplings}.) We derive the exact contraction rate
of $\check{P}$ with respect to the Euclidean metric, and we derive
the distribution of its coalescence times. The latter result is proven
in \citet{papp2025methodology} by observing that the discrete-time
reflection coupling can be obtained as a discretisation of a continuous-time
reflection coupling of Ornstein-Uhlenbeck processes, for which exact
calculations can be made. The former is an immediate consequence of
the following more general result, which may be of independent interest.
\begin{lem}
\label{lem:1d-gauss-max-contraction}For any maximal coupling $\left(X,X^{\prime}\right)$
of one-dimensional Gaussians $\mathcal{N}\left(m,v\right)$ and $\mathcal{N}\left(m^{\prime},v\right)$,
it holds that
\[
\mathbf{E}\left[\left|X-X^{\prime}\right|\right]=\left|m-m^{\prime}\right|.
\]
\end{lem}

\begin{proof}
Since the expression $\mathbf{E}\left[\left|X-X^{\prime}\right|\right]$
is invariant to shifting the means of both $\left(X,X^{\prime}\right)$
by the same amount, without loss of generality it suffices to prove
the result in the case $m'=-m$, $m>0$. Now, under any maximal coupling
$\left(X,X^{\prime}\right)$, it holds that $\left|X-X^{\prime}\right|=X-X^{\prime}$
with probability one. Indeed, this is trivially true when the samples
coalesce; when they do not coalesce, the samples must fall on opposite
sides of the origin. Therefore $\mathbf{E}\left[\left|X-X^{\prime}\right|\right]=\mathbf{E}\left[X-X^{\prime}\right]=2\cdot m,$
and the result follows.
\end{proof}

\begin{cor}
\label{cor:ar(1)-refmax-contraction}With $\mathsf{d}$ the Euclidean
metric, it holds that $\check{P}\in\check{\mathcal{K}}_{\mathsf{d},1}\left(1-\rho\right)$.
\end{cor}

\begin{prop}
\label{prop:ar(1)-refmax-meeting-time}Under $\check{P}$, with $\left(X_{0},Y_{0}\right)=\left(x,y\right)$,
it holds that
\[
\mathbf{P}\left(\tau_{0}>t\right)=2\cdot\Phi\left(\frac{\rho^{t}}{\sqrt{1-\rho^{2\cdot t}}}\cdot\frac{\left|x-y\right|}{2}\right)-1.
\]
\end{prop}

\begin{proof}
See Theorem~4.4.1 in \citet{papp2025methodology}.
\end{proof}

In this simple example the considered reflection-maximal coupling
contracts the Euclidean metric at the optimal rate $1-\rho$. By analogy
with the continuous-time reflection coupling of the corresponding
Ornstein-Uhlenbeck process, the reflection-maximal coupling is furthermore
known to be globally optimal in terms of the discrete metric \citep{connor2007coupling}:
it attains, conditional on the initialisations $\left(X_{0},Y_{0}\right)$,
the infimum in the definition of $\mathcal{T}_{\mathsf{d}_{0},1}$
between the marginal laws of $X_{t}$ and $Y_{t}$ for any $t$. This
illustrates that it can be feasible to implement CLUE rather efficiently,
with an overhead that is as low as the mixing time of the marginal
MCMC algorithm. Such `maximal' couplings are the cornerstone of practical
implementations of the CLUE \citep{jacob2020unbiased} and will feature
prominently in our other applications.

We can also assess the sharpness of the technique of Section \ref{subsec:positive-delta}
by virtue of the following lemma.
\begin{lem}
\label{lem:1d-gauss-max-discrete-contraction}For any maximal coupling
$\left(X,X^{\prime}\right)$ of one-dimensional Gaussians $\mathcal{N}\left(m,v\right)$
and $\mathcal{N}\left(m^{\prime},v\right)$, it holds that
\[
\mathbf{E}\left[\mathbf{1}\left[X\ne X^{\prime}\right]\right]\le\frac{1}{\sqrt{2\cdot\pi}}\cdot\frac{\left|m-m^{\prime}\right|}{\sqrt{v}}.
\]
\end{lem}

\begin{proof}
Under the considered coupling, compute using a first-order Taylor
expansion that
\[
\mathbf{P}\left(X\neq X^{\prime}\right)=2\cdot\Phi\left(\frac{\left|m-m^{\prime}\right|}{2\cdot\sqrt{v}}\right)-1\leq\frac{1}{\sqrt{2\cdot\pi}}\cdot\frac{\left|m-m^{\prime}\right|}{\sqrt{v}}.
\]
\end{proof}

Applying the technique of Section \ref{subsec:positive-delta} thus
results in a high-probability upper bound of order $\left(1-\rho\right)^{-1}\cdot\log\left(\Delta^{\left(1\right)}_{0}/\delta\right)$
on the time to coalescence; contrasting this with the exact expression
of the time to coalescence in Proposition \ref{prop:ar(1)-refmax-meeting-time}
immediately reveals that this bound is sharp.

We conclude this application by briefly discussing the `common random
numbers' (CRN) $\check{P}$, which samples the transition kernels
using synchronised Gaussian innovations. This coupling contracts the
Euclidean metric almost surely at the optimal rate $1-\rho$. Although
exact coalescence may not occur with this coupling, the chains become
vanishingly close in the long-time limit, and the CLUE with $\delta=0$
remains unbiased and has finite variance, suffering only from an infinite
run-time. Crucially, we can show that the moment bound of Proposition
\ref{prop:clue-correction-bound} is sharp here: for the identity
test function $f=\mathrm{id}$, the almost-sure nature of the contraction
means that all inequalities in the proof of the Proposition become
equalities, and our bound provides the exact expression of the variance.

\subsection{Independent Metropolis-Hastings Sampler}

We here treat the Independent Metropolis-Hastings (IMH) kernel $P.$
We write $q\gg\pi$ for the proposal distribution and $w=\pi/q$ for
the density of the target with respect to the proposal. The transition
$X\sim P\left(x,\cdot\right)$ proceeds by sampling a proposal $Z\sim q$,
then either accepting the proposal by setting $X=Z$ with probability
$\min\left\{ 1,w\left(Z\right)/w\left(x\right)\right\} ,$ or rejecting
the proposal by setting $X=x$. The geometric rate of convergence
of $P$ is characterised entirely by $\bar{w}=\mathrm{ess}_{q}\sup w$.
We assume for simplicity that $w$ takes all values in $\left[0,\bar{w}\right],$
which is ensured in almost all continuous settings.

We consider the CRN coupling $\check{P}$, which uses the same proposal
across kernels and attempts to accept the coupled proposal simultaneously
with maximal probability. This coupling is by now standard \citep{Liu1996metropolized,roberts2011quantitative,middleton2019unbiased,wang2022exact}.
We derive its exact contraction rate with respect to the discrete
metric and the exact distribution of its coalescence times. The analysis
is simplified considerably by the \emph{monotonicity} property satisfied
by this coupling \citep{roberts2011quantitative}: propagating $\left(X,Y\right)\sim\check{P}\left(\left(x,y\right),\cdot\right)$
from distinct states $\left(x,y\right)$ with $w\left(x\right)\geq w\left(y\right)$
(without loss of generality), coalescence can only occur if the $x$-chain
accepts its proposal, and otherwise one checks that the ordering $w\left(X\right)\geq w\left(Y\right)$
is preserved. Iterating, coalescence thus occurs at the first iteration
at which the chain with higher initial density $w$ accepts its proposal.
\begin{prop}
\label{prop:imh-crn-contraction}With $\mathsf{d}_{0}$ the discrete
metric, it holds that $\check{P}\in\check{\mathcal{K}}_{\mathsf{d}_{0},1}\left(\bar{w}^{-1}\right)$.
\end{prop}

\begin{proof}
Fix $x,y\in\mathcal{X}$ and assume without loss of generality that
$w\left(x\right)\geq w\left(y\right)$. If $x=y$, there is nothing
to be done. Otherwise, the two chains will coalesce if and only if
the $x$-chain accepts its proposal. This happens with probability
\begin{align*}
\alpha\left(x\right) & =\int q\left(\mathrm{d}z\right)\cdot\min\left\{ 1,\frac{w\left(z\right)}{w\left(x\right)}\right\} \\
 & \geq\int q\left(\mathrm{d}z\right)\cdot\min\left\{ 1,\frac{w\left(z\right)}{\bar{w}}\right\} \\
 & =\int q\left(\mathrm{d}z\right)\cdot\frac{w\left(z\right)}{\bar{w}}\\
 & =\bar{w}^{-1},
\end{align*}
and the result follows.
\end{proof}

\begin{prop}
\label{prop:imh-crn-meeting-time}Under $\check{P}$, with $\left(X_{0},Y_{0}\right)=\left(x,y\right)$,
it holds that
\[
\mathbf{P}\left(\tau_{0}>t\right)=\max\left\{ r\left(x\right),r\left(y\right)\right\} ^{t}\cdot\mathsf{d}_{0}\left(x,y\right),
\]
where $r=1-\alpha$ is the rejection probability out of a given state.
\end{prop}

\begin{proof}
If $x=y$, then the result is immediate. Otherwise, without loss of
generality, assume that $w\left(x\right)\geq w\left(y\right)$. Using
the monotonicity property of $\check{P}$, observe that $\tau>t$
if and only if the $x$ chain rejects all of the first $t$ steps,
which happens with probability $r\left(x\right)^{t}=\max\left\{ r\left(x\right),r\left(y\right)\right\} ^{t}$;
the result follows.
\end{proof}

The IMH distinguishes itself as a practical algorithm with non-trivial
invariant measure whose optimal coupling is implementable: as for
the reflection-maximal coupling of the AR(1) process, the CRN coupling
of the IMH can be shown to be globally-optimal in terms of the discrete
metric \citep{roberts2011quantitative,deligiannidis2026importance}.
In particular, we highlight that by Proposition \ref{prop:imh-crn-meeting-time}
the coupling recovers the exact convergence rate $\mathsf{TV}\left(\pi_{t},\pi\right)\asymp\left(1-\bar{w}^{-1}\right)^{t}$
of the marginal sampler \citep{wang2022exact}. From the practical
perspective, we see that the CLUE can be implemented with minimal
overhead compared to the marginal MCMC algorithm. From the perspective
of our theory, given the optimal contraction rate achieved by the
coupling we expect our variance bound of Proposition \ref{prop:clue-correction-bound}
to be sharp, and we can furthermore check that the technique of Section
\ref{subsec:positive-delta} results in a sharp bound of order $\bar{w}$
on the relaxation time.

\subsection{Slice Sampler}

We here treat a slice sampler \citep{neal2003slice} targeting a log-concave
spherically symmetric target $\pi$ of dimension $N$. The slice sampler
transition $X\sim P\left(x,\cdot\right)$ proceeds by first sampling
a `height' $H$ uniformly in $\left[0,\pi\left(x\right)\right]$,
then sampling $X$ uniformly from the superlevel set $\ell\left(H\right)=\left\{ x^{\prime}:\pi\left(x^{\prime}\right)\geq H\right\} .$
Due to the unimodality and spherical symmetry of the target, the superlevel
set $\ell\left(H\right)$ is a ball around the origin of radius $r\left(H\right),$
where $r=r_{\pi}$ is a decreasing function uniquely determined by
the target $\pi$. It thus follows that $X$ can be realised by setting
$X=r\left(H\right)\cdot U_{N},$ where $U_{N}$ is sampled uniformly
inside the unit ball around the origin.

We consider the following (greedy) maximal coupling $\left(X,Y\right)\sim\check{P}\left(\left(x,y\right),\cdot\right)$
with CRN residuals. Suppose without loss of generality that $\pi\left(x\right)\leq\pi\left(y\right)$.
We first sample $H_{x}$ uniformly from $\left[0,\pi\left(x\right)\right]$.
Then, with success probability $\frac{\pi\left(x\right)}{\pi\left(y\right)}\in\left[0,1\right]$,
we set $H_{y}=H_{x},$ and otherwise we set $H_{y}=\pi\left(x\right)+H_{x}\cdot\left(\pi\left(y\right)-\pi\left(x\right)\right)/\pi\left(x\right)$.
Finally, we use the same vector $U_{N}$ to draw $\left(X,Y\right)$.
We derive the contraction of this coupling with respect to the Euclidean
metric by drawing an analogy to the CRN coupling considered in \citet{natarovskii2021quantitative}.
\begin{prop}
\label{prop:slice-sampler-contraction}With \textup{$\mathsf{d}$}
the Euclidean metric, it holds that $\check{P}\in\check{\mathcal{K}}_{\mathsf{d},1}\left(\frac{1}{N+1}\right).$
\end{prop}

\begin{proof}
Let $\left(X,Y\right)\sim\check{P}\left(\left(x,y\right),\cdot\right)$.
Since $H_{x}\leq H_{y}$ holds almost surely, we have $\left\Vert X-Y\right\Vert =\left\{ r\left(H_{x}\right)-r\left(H_{y}\right)\right\} \cdot\left\Vert U_{N}\right\Vert ,$
and consequently we obtain that 
\[
\mathbf{E}\left[\left\Vert X-Y\right\Vert \right]=\left\{ \mathbf{E}\left[r\left(H_{x}\right)\right]-\mathbf{E}\left[r\left(H_{y}\right)\right]\right\} \cdot\mathbf{E}\left[\left\Vert U_{N}\right\Vert \right].
\]
Observe that this depends only on the marginal laws of $\left(H_{x},H_{y}\right).$
Furthermore, observe that we would have obtained the same identity
had we used a CRN coupling, which would instead sample the heights
as $\left(H_{x},H_{y}\right)=(\pi\left(x\right)\cdot U,\pi\left(y\right)\cdot U)$
based on a uniform $\left[0,1\right]$ draw $U$. The contractivity
of the considered coupling is thus identical to that of the CRN coupling,
for which \citep{natarovskii2021quantitative} shows that
\[
\mathbf{E}\left[\left\Vert X-Y\right\Vert \right]\le\left(1-\frac{1}{N+1}\right)\cdot\left\Vert x-y\right\Vert ,
\]
and the claim follows.
\end{proof}

The local contraction constant of this coupling with respect to the
discrete metric is tractable, since the samples coalesce if and only
if the heights coincide:
\[
\mathbf{P}\left(X\neq Y\right)=1-\frac{\min\left\{ \pi\left(x\right),\pi\left(y\right)\right\} }{\max\left\{ \pi\left(x\right),\pi\left(y\right)\right\} }.
\]
The technique of Section \ref{subsec:positive-delta} can then be
applied to obtain global contraction in a hybrid metric when $\log\pi$
satisfies a modulus of continuity assumption. We here assume Lipschitz
continuity $\left\Vert \log\pi\right\Vert _{\mathrm{Lip}}\le\ell,$
in which case $\mathbf{P}\left(X\neq Y\right)\le1-\exp\left(-\ell\cdot\left\Vert x-y\right\Vert \right)\le\ell\cdot\left\Vert x-y\right\Vert $.
This results in the following contraction bound for the metric $\mathsf{d}_{\eta}\left(x,y\right)=\left\Vert x-y\right\Vert +\eta\cdot\mathbf{1}\left[x\neq y\right]$
with $\eta=\left\{ 2\cdot\ell\cdot(N+1)\right\} ^{-1}$ :
\[
\mathbf{E}\left[\mathsf{d}_{\eta}\left(X,Y\right)\right]\le\left(1-\frac{1}{2\cdot\left(N+1\right)}\right)\cdot\mathsf{d}_{\eta}\left(x,y\right).
\]
Choosing $\delta=\eta/2$, which allows for exact coalescence, the
time to coalescence scales as $N\cdot\log\left(\Delta^{(1)}_{0}\cdot\ell\cdot N\right)$. 

From the theoretical perspective, Example 2.6 of \citet{natarovskii2021quantitative}
shows that the contraction rate of Proposition \ref{prop:slice-sampler-contraction}
is sharp, and in this sense we expect our variance bound of Proposition
\ref{prop:clue-correction-bound} and our time-to-coalescence bound
to have a sharp dependence on the dimension $N$. By contrast, numerical
experiments suggest that the dependence of the latter on the Lipschitz
constant $\ell$ may be spurious, but we were unable to improve this
dependence by adapting the technique of Section \ref{subsec:positive-delta}.
In any case, any potential looseness is only logarithmic in $\ell.$

From the methodological perspective, we devised the implemented coupling
of the slice sampler by modifying the CRN coupling to allow for exact
coalescence. The CRN coupling, as a center-outward monotone rearrangement
of spherically symmetric distributions, contracts the Euclidean metric
optimally; the proof of Proposition \ref{prop:slice-sampler-contraction}
shows that our modified coupling attains the exact same contraction
rate. This suggests that one need not sacrifice the performance of
a coupling in order to obtain exact coalescence, echoing empirical
observations made in methodological works \citep{dau2023backward,papp2025scalable}.

\subsection{Gibbs Sampler}

We here analyze a random-scan Gibbs sampler\footnote{Also known as `Glauber dynamics' and the `heat-bath algorithm' in
the physics community.} on a Gaussian target $\pi=\mathcal{N}\left(0_{N},\mathsf{Q}^{-1}\right)$
with a strictly diagonally-dominant precision matrix. For a tolerance
$h\in(0,1)$, we assume that the precision $\mathsf{Q}$ satisfies
\[
\forall i,\qquad\sum_{j\in\left\llbracket N\right\rrbracket \setminus\left\{ i\right\} }\frac{\left|Q_{i,j}\right|}{Q_{j,j}}\leq\left(1-h\right).
\]
For such kernels $P,$ the classical Dobrushin influence criterion
\citep{dobrushin1968description,dobrushin1970prescribing,dobrushin1985constructive,dobrushin1985completely,hayes2006simple,wang2014convergence,wang2017convergence}
can be used to show rapid convergence at rate $\ge h$ and a mixing
time guarantee of order $h^{-1}\cdot\log N$. Dobrushin's proof is
entirely constructive: based on an explicit coupling of the coordinate-wise
Gibbs conditionals, one converts the contractivity of these univariate
conditionals into joint contractivity of the high-dimensional Gibbs
kernel. In the same spirit, working at the level of coordinate-wise
updates, we apply the technique of Section \ref{subsec:positive-delta}
to derive the contractivity of all coupling kernels $\check{P}$ that
consist of choosing the same coordinate $i,$ then applying maximal
couplings of the Gibbs conditionals
\[
P_{i}\left(x,\cdot\right)\sim\mathcal{N}\left(-Q^{-1}_{i,i}\cdot\sum_{j\in\left\llbracket N\right\rrbracket \setminus\left\{ i\right\} }Q_{i,j}\cdot x_{j},Q^{-1}_{i,i}\right).
\]

\begin{prop}
\label{prop:sdd-gibbs-contract} Let $\mathsf{d}_{i,\eta_{i}}\left(x_{i},y_{i}\right)=|x_{i}-y_{i}|+\eta_{i}\cdot\mathbf{1}\left[x_{i}\neq y_{i}\right]$
and let $\eta_{i}=\sqrt{2\cdot\pi}\cdot\eta\cdot Q^{-\frac{1}{2}}_{i,i}.$
With metric $\mathsf{d}_{\eta}\left(x,y\right)=\sum_{i\in\left\llbracket N\right\rrbracket }\mathsf{d}_{i,\eta_{i}}\left(x_{i},y_{i}\right),$
for any $\eta\leq\frac{h}{1-h}$ it holds that $\check{P}\in\check{\mathcal{K}}_{\mathsf{d}_{\eta},1}\left(\frac{h-\eta\cdot\left(1-h\right)}{N}\right)$.
\end{prop}

\begin{proof}
We first recall from Lemmas \ref{lem:1d-gauss-max-contraction} and
\ref{lem:1d-gauss-max-discrete-contraction}, that any maximal coupling
$\left(X,X^{\prime}\right)$ of univariate Gaussian distributions
$\mathcal{N}\left(m,v\right)$ and $\mathcal{N}\left(m^{\prime},v\right)$
satisfies
\begin{align*}
\mathbf{E}\left[\left|X-X^{\prime}\right|\right] & =\left|m-m^{\prime}\right|,\\
\mathbf{P}\left(X\neq X^{\prime}\right) & \leq\frac{1}{\sqrt{2\cdot\pi}}\cdot\frac{\left|m-m^{\prime}\right|}{\sqrt{v}}.
\end{align*}
We now assume that $\left(x,y\right)$ differ only in coordinate $j,$
and we consider a maximal coupling $(X_{i},Y_{i})\sim\left(P_{i}\left(x,\cdot\right),P_{i}\left(y,\cdot\right)\right)$.
We obtain
\begin{align*}
\mathbf{E}\left[\mathsf{d}_{i,\eta_{i}}\left(X_{i},Y_{i}\right)\right] & \leq\left|-Q^{-1}_{i,i}\cdot Q_{i,j}\cdot\left(x_{j}-y_{j}\right)\right|+\eta_{i}\cdot\frac{1}{\sqrt{2\cdot\pi}}\cdot\frac{\left|-Q^{-1}_{i,i}\cdot Q_{i,j}\cdot\left(x_{j}-y_{j}\right)\right|}{\sqrt{Q^{-1}_{i,i}}}\\
 & =\left(1+\frac{1}{\sqrt{2\cdot\pi}}\cdot\eta_{i}\cdot Q^{\frac{1}{2}}_{i,i}\right)\cdot\frac{\left|Q_{i,j}\right|}{Q_{i,i}}\cdot\left|x_{j}-y_{j}\right|\\
 & \leq\left(1+\frac{1}{\sqrt{2\cdot\pi}}\cdot\eta_{i}\cdot Q^{\frac{1}{2}}_{i,i}\right)\cdot\frac{\left|Q_{i,j}\right|}{Q_{i,i}}\cdot\mathsf{d}_{j,\eta_{j}}\left(x_{j},y_{j}\right).
\end{align*}
Thereafter taking $\eta_{i}=\sqrt{2\cdot\pi}\cdot\eta\cdot Q^{-\frac{1}{2}}_{i,i}$
results in
\begin{align*}
\mathbf{E}\left[\mathsf{d}_{i,\eta_{i}}\left(X_{i},Y_{i}\right)\right] & \leq\left(1+\eta\right)\cdot\frac{\left|Q_{i,j}\right|}{Q_{i,i}}\cdot\mathsf{d}_{j,\eta_{j}}\left(x_{j},y_{j}\right).
\end{align*}
Finally, Dobrushin's argument (e.g. \citep{wang2014convergence})
yields that for arbitrary $(x,y),$ under the considered coupling
$(X,Y)\sim\check{P}((x,y),\cdot)$, it holds that
\begin{align*}
\mathbf{E}\left[\mathsf{d}_{\eta}\left(X,Y\right)\right] & \leq\left(1-\frac{h-\eta\cdot\left(1-h\right)}{N}\right)\cdot\mathsf{d}_{\eta}\left(x,y\right).
\end{align*}
The claimed result follows.
\end{proof}

By Proposition \ref{prop:sdd-gibbs-contract}, it suffices to take
$\delta=\eta\cdot\min_{i}Q^{-1/2}_{i,i}$ to obtain exact coalescence
(and therefore unbiasedness in CLUE). From the complexity bound of
Proposition \ref{prop:sdd-gibbs-contract}, with this choice of $\delta$
the number of iterations until coalescence scales as
\[
\frac{1}{\check{\kappa}_{1}}\cdot\log\left(\frac{\Delta^{(1)}_{0}}{\delta}\right)\sim\frac{N}{h-\eta\cdot\left(1-h\right)}\cdot\log\left(\frac{\left(\sum_{i\in\left\llbracket N\right\rrbracket }\Delta^{(1)}_{0,i}\right)+\eta\cdot\left(\sum_{i\in\left\llbracket N\right\rrbracket }Q^{-\frac{1}{2}}_{i,i}\right)}{\eta\cdot\min_{i}Q^{-1/2}_{i,i}}\right),
\]
where $\Delta^{(1)}_{0,i}=\mathbf{E}\left[\left|X_{0,i}-X_{0,i}'\right|\right].$
Taking $\eta=\frac{h}{2}$ leads to a bound of the order
\[
\frac{N}{h}\cdot\left\{ \log N+\log\left(\frac{\max_{i}Q^{1/2}_{i,i}\cdot\max_{i}\Delta^{(1)}_{0,i}}{h}\right)\right\} .
\]
Counted in sweeps of $N$ single-site updates, the complexity thus
scales near-linearly in $h^{-1}$ and logarithmically in the dimension
$N.$ 

From the methodological perspective, our analysis indicates that simple
coordinate-wise maximal couplings of Gibbs samplers can be expected
to perform well when the target has a suitably weak dependence structure,
echoing the empirical observations of methodological works \citep{jacob2020unbiased,ceriani2026linear}.
In terms of its sharpness, our analysis recovers the logarithmic dimensional
scaling observed in the experiment of Figure 2(b) of \citet{jacob2020unbiased},
where a closely related Metropolis-within-Gibbs sampler with a coordinate-wise
maximal coupling with independent residuals was used.

While our analysis does not cover the case of strongly-dependent targets,
empirical results \citep{jacob2020unbiased,biswas2022coupling,ceriani2026linear}
indicate that coordinate-wise maximal couplings cannot be expected
to perform well in this setting, and in some cases may even have a
complexity that scales exponentially in the dimension. Instead, in
cases with strong dependence, one can often obtain practical couplings
of Gibbs samplers by modifying CRN couplings, which in particular
are known to contract optimally for Gaussian targets. The analysis
of such couplings is beyond the scope of the present manuscript; the
interested reader may instead refer to \citep{biswas2022coupling,ceriani2026linear}.

\section*{Acknowledgements}

TPP was supported by Singapore MOE AcRF Tier 2 grants MOE-T2EP20123-0010
and MOE-T2EP20223-0011.

\bibliographystyle{abbrvnat-nourl}
\addcontentsline{toc}{section}{\refname}\bibliography{coup_mcmc}

\appendix

\section{Additional Details}\label{sec:appendix}

\subsection{A Note on $\mathcal{T}\chi$ Inequalities}\label{subsec:transport-chi-squared}

The $\mathcal{T}\chi$ inequalities introduced in Section \ref{subsec:notation}
are not completely standard in this literature, though are closely
related to other more prominent geometric functional inequalities.
We take a moment here to discuss the strength of these inequalities,
and how one might check them in practice.

Following Lemma \ref{lem:transport-chi-squared-equiv}, the $\mathcal{T}\chi$
inequality is equivalent to a uniform control on the variance of all
$1$-Lipschitz functions. Now, for such $f$, one can always make
the crude bound
\begin{align*}
\mathbf{Var}\left[f\left(X\right)\right] & =\int\mu\left(\mathrm{d}x\right)\cdot\mu\left(\mathrm{d}x^{\prime}\right)\cdot\frac{\left|f\left(x\right)-f\left(x^{\prime}\right)\right|^{2}}{2}\\
 & \leq\int\mu\left(\mathrm{d}x\right)\cdot\mu\left(\mathrm{d}x^{\prime}\right)\cdot\frac{\mathsf{d}\left(x,x^{\prime}\right)^{2}}{2}=:V_{\text{s}}
\end{align*}
to see that for all $\mu$ of finite `spatial variance' $V_{\text{s}}$,
it holds that $\mu\in\mathcal{T}\chi\left(V_{\text{s}}\right)$. Conversely,
under a $\mathcal{T}\chi\left(V\right)$ inequality, one can consider
the test function $f:x\mapsto\mathsf{d}\left(x,x_{0}\right)$ to see
that
\[
\mathbf{E}\left[\mathsf{d}\left(X,x_{0}\right)^{2}\right]\leq\mathbf{E}\left[\mathsf{d}\left(X,x_{0}\right)\right]^{2}+V<\infty,
\]
i.e. provided that $\mathbf{E}\left[\mathsf{d}\left(X,x_{0}\right)\right]$
is finite for some (hence all) choice(s) of $x_{0}$, it follows that
$\mathbf{E}\left[\mathsf{d}\left(X,x_{0}\right)^{2}\right]$ is also
finite for any choice of $x_{0}$. One can then argue that
\begin{align*}
\int\mu\left(\mathrm{d}x\right)\cdot\mu\left(\mathrm{d}x^{\prime}\right)\cdot\mathsf{d}\left(x,x^{\prime}\right)^{2} & \leq\int\mu\left(\mathrm{d}x\right)\cdot\mu\left(\mathrm{d}x^{\prime}\right)\cdot\left(\mathsf{d}\left(x,x_{0}\right)+\mathsf{d}\left(x^{\prime},x_{0}\right)\right)^{2}\\
 & \leq2\cdot\int\mu\left(\mathrm{d}x\right)\cdot\mu\left(\mathrm{d}x^{\prime}\right)\cdot\left(\mathsf{d}\left(x,x_{0}\right)^{2}+\mathsf{d}\left(x^{\prime},x_{0}\right)^{2}\right)\\
 & =4\cdot\mathbf{E}\left[\mathsf{d}\left(X,x_{0}\right)^{2}\right]<\infty
\end{align*}
to see that the `spatial variance' of $\mu$ is also finite. As a
result, $\mathcal{T}\chi$ is qualitatively equivalent to the property
of `finite spatial variance', which is really rather weak. 

Remark that the specific bound above can be rather crude, reflecting
a potentially spurious dimension-dependence of the constant $V$.
For example, in the case of a $d$-dimensional standard Gaussian,
the sharp value of $V$ is $1$, whereas the upper bound given here
involves a dimensional factor of $\mathbf{E}\left[\mathsf{d}\left(X,x_{0}\right)^{2}\right]\geq d$.
With this being said, for specific practical examples, it is not particularly
hard to find more effective bounds on $V$.

In the case of the Euclidean distance, rewriting the same inequality
with the `2-Wasserstein' metric $\mathcal{T}_{2}$ in place of $\mathcal{T}_{1}$
leads to an inequality with stronger implications, being quantitatively
equivalent to the Poincaré inequality, see \citep{ding2015note,ledoux2018remarks,liu2020poincare}.
That moving from $\mathcal{T}_{1}$ to $\mathcal{T}_{2}$ can entail
a much stronger functional inequality is somehow not entirely unanticipated
in view of the corresponding story for transport-entropy inequalities,
where the $p=1$ case is known to be equivalent to sub-Gaussianity,
while the $p=2$ case implies a Poincaré inequality and various other
strong consequences; see e.g. \citep{bobkov1999exponential,gozlan2010transport}
for further discussion. Note also that the Assumption that `for all
$x\in\mathcal{X}$, $P\left(x,\cdot\right)\in\mathcal{T}\chi\left(v\right)$'
is sometimes \citep{hermon2026concentration} referred to as a `local
Poincaré inequality', in loose accordance with this.

\subsection{`Beyond Variance' for CLUE}\label{subsec:guarantees-beyond-variance}

The results of this manuscript focus on controlling the variance of
the estimators in question for simplicity and interpretability. Experts
will realise that stronger forms of concentration (such as exponential
inequalities) are sometimes available under contractivity-type assumptions
\citep{djellout2004transportation,joulin2010curvature}. We gave this
consideration, but it appeared challenging to synthesise appropriate
assumptions which would yield similar guarantees in our coupled setting.
The issue is with the bias-correction term $\Delta\widehat{F}^{\left(\delta\right)}_{L,B,T}$.
While $\mathsf{d}\left(X_{t},Y_{t}\right)$ contracts exponentially
quickly towards $0$ under our assumptions, standard techniques of
obtaining concentration inequalities would additionally require us
to establish that the \emph{coupled process} $\left(X_{t},Y_{t}\right)$
contracts well to its (quite degenerate!) invariant measure. In turn,
this appeared to require particularly narrow conditions on the coupled
kernels $\check{P}$, such as almost-sure contraction. (Such conditions
might nevertheless be valid for certain contractive iterated random
function systems or common random numbers couplings.)

Working with the variance enables simpler proofs and a cleaner discussion.
Given that the methodology in question produces independent unbiased
estimates for quantities of interest, one can instead draw on the
extensive statistical literature surrounding robust mean estimation
to obtain improved confidence sets, see \citep{catoni2012challenging,lugosi2019mean,lugosi2019sub}
for representative approaches.

\subsection{Assuming only `Local Contraction'?}\label{subsec:local-contraction}

We recall the intuition at the end of Section \ref{subsec:assumptions}:
for the CLUE method to work well, perhaps it suffices to have good
contraction on a set of large mass under $\pi$. The contention of
this Section is that in some natural settings, this already implies
a global contraction in another metric.

Indeed, assume that $\mathcal{C}\subseteq\mathcal{X}$ is such that
\[
x,x^{\prime}\in\mathcal{C}\implies\mathcal{T}_{\mathsf{d},1}\left(P\left(x,\cdot\right),P\left(x^{\prime},\cdot\right)\right)\leq\left(1-\kappa_{1}\right)\cdot\mathsf{d}\left(x,x^{\prime}\right),
\]
and that $\mathcal{C}$ `is returned to quickly', in the following
sense: given $X_{0}=x\in\mathcal{X}$, define
\[
\tau_{\mathcal{C}}=\min\left\{ t\in\mathbf{N}:X_{t}\in\mathcal{C}\right\} ,
\]
and assume that for some $\lambda\in\left(0,1\right)$, the moment-generating
function of $\tau_{\mathcal{C}}$ exists, i.e. defining 
\[
V\left(x\right)=\mathbf{E}\left[\lambda^{-\tau_{\mathcal{C}}}\mid X_{0}=x\right],
\]
$V$ is finite for all $x$. Routine arguments (see e.g. Chapter 15
of \citet{meyn2012markov}) then establish that $V$ satisfies a Lyapunov-type
drift condition under $P$.

From this perspective, it is then natural to consider semi-metrics
of the form
\[
\mathsf{d}^{\left(\theta\right)}_{V}\left(x,x^{\prime}\right)=\mathsf{d}\left(x,x^{\prime}\right)^{\theta}\cdot\left(V\left(x\right)+V\left(x^{\prime}\right)\right)^{1-\theta},\qquad\theta\in\left(0,1\right),
\]
which are able to emphasise both the benefits of local contraction
and global drift towards the contracting set $\mathcal{C}$. Following
e.g. \citep{eberle2019quantitative,qin2022geometric,del2025kantorovich},
under some relatively mild additional assumptions on the behaviour
of the kernel $P$, it is possible to couple $P\left(x,\cdot\right)$
and $P\left(x^{\prime},\cdot\right)$ so that for some $\rho^{\left(\theta\right)}_{V}\in\left(0,1\right)$,
\[
\forall x,x^{\prime}\in\mathcal{X},\qquad\mathbf{E}\left[\mathsf{d}^{\left(\theta\right)}_{V}\left(X,X^{\prime}\right)\right]\leq\rho^{\left(\theta\right)}_{V}\cdot\mathsf{d}^{\left(\theta\right)}_{V}\left(x,x^{\prime}\right).
\]
While this is not a metric contraction condition in its own right
(since $\mathsf{d}^{\left(\theta\right)}_{V}$ is not generally a
metric), it can nevertheless be used as the basis for constructing
a `genuine' metric which is indeed contracted by $P$, arguing as
follows. Take $\rho\in\left(\rho^{\left(\theta\right)}_{V},1\right),$
and define a putative distance $\mathsf{d}^{\left(\theta,\rho\right)}$
by
\[
\mathsf{d}^{\left(\theta,\rho\right)}\left(x,x^{\prime}\right)=\inf\left\{ \mathbf{E}\left[\sum_{t\geq0}\frac{\mathsf{d}\left(X_{t},X^{\prime}_{t}\right)^{\theta}}{\rho^{t}}\right]\right\} ,
\]
where the infimum is taken over all co-adapted couplings of semi-infinite
trajectories $\left\{ X_{t}:t\geq0\right\} $, $\left\{ X^{\prime}_{t}:t\geq0\right\} $,
starting from $x$ and $x^{\prime}$ respectively. The semi-metric
contraction condition then allows to show that $\mathsf{d}^{\left(\theta,\rho\right)}\left(x,x^{\prime}\right)$
is finite (and even that it can be bounded as $\mathsf{d}^{\left(\theta,\rho\right)}\left(x,x^{\prime}\right)\leq\frac{\rho}{\rho-\rho^{\left(\theta\right)}_{V}}\cdot\mathsf{d}^{\left(\theta\right)}_{V}\left(x,x^{\prime}\right)$).
The remaining conditions to be a genuine metric are straightforward
to check.

To show contraction, pick an arbitrary coupling of trajectories from
$\left(x,x^{\prime}\right)$, and consider its decomposition into
i) the transition to $\left(X_{1},X^{\prime}_{1}\right)$, and ii)
all subsequent transitions to $\left\{ \left(X_{t},X^{\prime}_{t}\right):t>1\right\} $.
Given $\left(X_{1},X^{\prime}_{1}\right)$, the remaining transitions
are a valid coupling started from this pair, and so for each $\left(X_{1},X^{\prime}_{1}\right)$,
it holds that
\[
\mathbf{E}\left[\sum_{t\geq1}\frac{\mathsf{d}\left(X_{t},X^{\prime}_{t}\right)^{\theta}}{\rho^{t}}\mid X_{1},X^{\prime}_{1}\right]\geq\frac{\mathsf{d}^{\left(\theta,\rho\right)}\left(X_{1},X^{\prime}_{1}\right)}{\rho}.
\]
Returning to the definition of $\mathsf{d}^{\left(\theta,\rho\right)}$,
extract the (deterministic) first term of the sum to see that (with
infima now taken over one-step couplings of $\left(P\left(x,\cdot\right),P\left(x^{\prime},\cdot\right)\right)$,
rather than trajectory-level couplings)
\begin{align*}
\mathsf{d}^{\left(\theta,\rho\right)}\left(x,x^{\prime}\right) & \geq\inf\left\{ \mathsf{d}\left(x,x^{\prime}\right)^{\theta}+\mathbf{E}\left[\frac{\mathsf{d}^{\left(\theta,\rho\right)}\left(X_{1},X^{\prime}_{1}\right)}{\rho}\right]\right\} \\
\implies\qquad\inf\left\{ \mathbf{E}\left[\mathsf{d}^{\left(\theta,\rho\right)}\left(X_{1},X^{\prime}_{1}\right)\right]\right\}  & \leq\rho\cdot\left\{ \mathsf{d}^{\left(\theta,\rho\right)}\left(x,x^{\prime}\right)-\mathsf{d}\left(x,x^{\prime}\right)^{\theta}\right\} \\
 & \leq\rho\cdot\mathsf{d}^{\left(\theta,\rho\right)}\left(x,x^{\prime}\right),
\end{align*}
i.e. that $\mathsf{d}^{\left(\theta,\rho\right)}$ is contracted on
average by the dynamics of $P$.

We note finally that this argument certainly hinges on the return
times to the contractive set $\mathcal{C}$ having exponential tails;
in the case of heavier-tailed return times, this argument would not
be expected to go through.

\subsection{Omitted Descriptions of Couplings}\label{subsec:extra-couplings}

The reflection-maximal coupling $(X,X')$ of multidimensional Gaussians
$\mathcal{N}(m,\mathbf{\Sigma})$ and $\mathcal{N}(m',\mathbf{\Sigma})$
proceeds as follows. We compute a matrix $\mathbf{L}$ satisfying
$\mathbf{L}\cdot\mathbf{L}^{\top}=\mathbf{\Sigma}$, such as the Cholesky
factor or the positive definite matrix square-root. We sample $Z\sim\mathcal{N}(0,\mathbf{I})$
and we set $X=m+\mathbf{L}\cdot Z$. With probability $\min\left\{ 1,\mathcal{N}(X;m',\mathbf{\Sigma})/\mathcal{N}(X;m,\mathbf{\Sigma})\right\} $,
we set $X'=X$. Otherwise, we define 
\[
z=\mathbf{L}^{-1}\left(m'-m\right),\quad e=z/\left\Vert z\right\Vert ,\quad Z'=Z-2\cdot(e^{\top}\cdot Z)\cdot e,
\]
and we set $X'=m'+\mathbf{L}\cdot Z'$. (In one dimension, we simply
set $Z'=-Z$ for the reflection event.)

\subsection{The Dobrushin Criterion}\label{subsec:dobrushin}

We spell out here the details of the Dobrushin criterion as applied
to Gibbs samplers on metric spaces of product type; write $\pi$ for
the target measure in question, and write $\mathcal{X}=\prod_{k\in\left\llbracket N\right\rrbracket }\mathcal{X}_{k}$
for the state space. Suppose that for each $i,j\in\left\llbracket N\right\rrbracket $,
there exists a constant $c_{i,j}\geq0$ such that for all $x_{-i},x^{\prime}_{-i}\in\prod_{k\in\left\llbracket N\right\rrbracket \setminus\left\{ i\right\} }\mathcal{X}_{k}$
differing only in their $j$th coordinate, there holds the `influence'
bound
\[
\mathcal{T}_{\mathsf{d}_{i},1}\left(\pi_{i}\left(\cdot\mid x_{-i}\right),\pi_{i}\left(\cdot\mid x^{\prime}_{-i}\right)\right)\leq c_{i,j}\cdot\mathsf{d}_{j}\left(x_{j},x^{\prime}_{j}\right).
\]
Under this condition, it follows from the triangle inequality that
for arbitrary $x_{-i},x^{\prime}_{-i}\in\prod_{k\in\left\llbracket N\right\rrbracket \setminus\left\{ i\right\} }\mathcal{X}_{k}$,
one can bound
\[
\mathcal{T}_{\mathsf{d}_{i},1}\left(\pi_{i}\left(\cdot\mid x_{-i}\right),\pi_{i}\left(\cdot\mid x^{\prime}_{-i}\right)\right)\leq\sum_{j\in\left\llbracket N\right\rrbracket \setminus\left\{ i\right\} }c_{i,j}\cdot\mathsf{d}_{j}\left(x_{j},x^{\prime}_{j}\right).
\]
Assume in what follows that the column-wise Dobrushin criterion holds:
\[
\max_{j\in\left\llbracket N\right\rrbracket }\sum_{i\in\left\llbracket N\right\rrbracket \setminus\left\{ j\right\} }c_{i,j}\leq1-h,\qquad h>0.
\]
For a random-scan Gibbs sampler, the influence bounds imply that for
each $i$, it holds from arbitrary initial conditions $\left(x,x^{\prime}\right)$
that 
\begin{align*}
\mathbf{E}\left[\mathsf{d}_{i}\left(X_{i},X^{\prime}_{i}\right)\right] & \leq\left(1-\frac{1}{N}\right)\cdot\mathsf{d}_{i}\left(x_{i},x^{\prime}_{i}\right)+\frac{1}{N}\cdot\sum_{j\in\left\llbracket N\right\rrbracket \setminus\left\{ i\right\} }c_{i,j}\cdot\mathsf{d}_{j}\left(x_{j},x^{\prime}_{j}\right).
\end{align*}
Summing across $i$, see that for $\mathsf{d}\left(x,x^{\prime}\right)=\sum_{i\in\left\llbracket N\right\rrbracket }\mathsf{d}_{i}\left(x_{i},x^{\prime}_{i}\right)$,
one can bound
\begin{align*}
\mathbf{E}\left[\mathsf{d}\left(X,X^{\prime}\right)\right] & \leq\left(1-\frac{1}{N}\right)\cdot\mathsf{d}\left(x,x^{\prime}\right)+\frac{1}{N}\cdot\sum_{i\in\left\llbracket N\right\rrbracket }\sum_{j\in\left\llbracket N\right\rrbracket \setminus\left\{ i\right\} }c_{i,j}\cdot\mathsf{d}_{j}\left(x_{j},x^{\prime}_{j}\right)\\
 & =\left(1-\frac{1}{N}\right)\cdot\mathsf{d}\left(x,x^{\prime}\right)+\frac{1}{N}\cdot\sum_{j\in\left\llbracket N\right\rrbracket }\left(\sum_{i\in\left\llbracket N\right\rrbracket \setminus\left\{ j\right\} }c_{i,j}\right)\cdot\mathsf{d}_{j}\left(x_{j},x^{\prime}_{j}\right)\\
 & \leq\left(1-\frac{1}{N}\right)\cdot\mathsf{d}\left(x,x^{\prime}\right)+\frac{1-h}{N}\cdot\sum_{j\in\left\llbracket N\right\rrbracket }\mathsf{d}_{j}\left(x_{j},x^{\prime}_{j}\right)\\
 & =\left(1-\frac{h}{N}\right)\cdot\mathsf{d}\left(x,x^{\prime}\right),
\end{align*}
i.e. that the Hamming-type metric $\mathsf{d}$ is contracting with
curvature $\geq\frac{h}{N}$.
\end{document}